\documentclass[a4paper,fleqn]{cas-sc}

\usepackage[numbers]{natbib}
\usepackage{tabularx}
\usepackage{array}
\usepackage{booktabs}

\def\tsc#1{\csdef{#1}{\textsc{\lowercase{#1}}\xspace}}
\tsc{WGM}
\tsc{QE}
\tsc{EP}
\tsc{PMS}
\tsc{BEC}
\tsc{DE}
\begin{document}
\let\WriteBookmarks\relax
\def\floatpagepagefraction{1}
\def\textpagefraction{.001}
\shorttitle{Representation Deficits in Audio Deepfake Detection: A Mechanistic Analysis
}
\shortauthors{Umar et~al.}
%\begin{frontmatter}

\title [mode = title]{Why Do Audio Deepfake Detectors Fail Out-of-Distribution? A Mechanistic Analysis Across Languages and Generators}                      
% \tnotemark[1,2]

% Author 1: Corresponding Author
\author[1]{Waleed Umar}
\cormark[1]
\ead{waleedumar85@gmail.com}

% Author 2  
\author[2]{Ayesha Sahar}
\ead{ayeshasahar020@gmail.com}

% Author 3
\author[1]{Tahir Mustafa Madni}
\ead{tahir_mustafa@comsats.edu.pk}

% Author 4
\author[1]{Tehseen Zia}
\ead{tehseen.zia@comsats.edu.pk}

% Author 5
\author[1]{Uzair Iqbal}
% \ead{sajid.anwar@imsciences.edu.pk}

% Institutional Affiliations

\affiliation[1]{
    organization={COMSATS University Islamabad},
    city={Islamabad},
    country={Pakistan}
}

\affiliation[2]{
    organization={Air University},
    city={Kharian},
    country={Pakistan}
}

\cortext[cor1]{Corresponding author}

\begin{abstract}
Audio deepfake detectors perform well on in-distribution speech but often degrade under unseen languages and synthesis conditions. Whether these failures arise from insufficient representation of spoof evidence or an inability to use existing evidence remains unclear. We investigate this question using Top-$K$ sparse autoencoders (SAEs) applied to intermediate representations of self-supervised speech encoders.

In a WavLM-based detector, we identify four SAE features associated with phase irregularities, prosodic artifacts, and spectral artifacts. Across English and Urdu, these features exhibit higher activation in correctly detected deepfakes than in false negatives. We characterize this phenomenon as a \emph{representation deficit}: reduced activation along latent directions associated with spoof evidence.

We evaluate this finding through zero-shot experiments across two speech encoders (WavLM and Wav2Vec~2.0), four languages (English, Urdu, Arabic, and German), and three synthesis architectures (Bark, XTTS-v1.1, and XTTS-v2). Without retraining or feature tuning on external datasets, targeted latent interventions recover $48.2\%$--$49.5\%$ of false negatives on the Arabic and German MLAAD benchmarks, reaching $77.8\%$ for XTTS-v2. Conversely, feature ablation causes $27.1\%$--$27.4\%$ of correctly detected external deepfakes to be misclassified as real. These findings link out-of-distribution detection failures to a reproducible deficit in latent spoof representations and establish the causal influence of the identified features on detector decisions.

\end{abstract}


\maketitle

\section{Introduction}

Advances in neural speech synthesis, including latent diffusion models, neural audio codecs and autoregressive transformers have increased the threat posed by audio deepfakes in social engineering, biometric spoofing and misinformation. Modern speech anti-spoofing countermeasures have shifted from handcrafted spectral features toward representations learned by self-supervised learning (SSL) speech models, such as WavLM and Wav2Vec~2.0 \cite{10890563,chen2025robust}. Despite strong performance on in-distribution benchmarks such as ASVspoof, SSL-based detectors often degrade under out-of-distribution (OOD) conditions involving unseen datasets, recording conditions, or generative architectures \cite{10890563,10889022}. This raises a fundamental question: do detection failures arise from insufficient representation of spoof evidence or from the detector's inability to use evidence already encoded in its representations?

This question is particularly relevant in multilingual settings, where detection failures on non-English speech are often attributed to differences in phonetic inventories, pronunciation, and accents \cite{11461835,kim25g_interspeech}. However, conventional evaluation treats speech models as black boxes, offering limited insight into how these shifts affect internal detection mechanisms. Forensic studies have identified localized acoustic cues, including vocoder-related phase inconsistencies and unvoiced phonetic transitions, as evidence of synthetic speech \cite{10890861}. Probing and saliency methods alone, however, cannot establish the causal role of internal features associated with these artifacts. How spoof-related representations differ between correctly detected and missed deepfakes therefore remains insufficiently understood.

Mechanistic interpretability provides an approach to studying the internal representations underlying model behavior \cite{gao2025scaling,makelov2025towards}. Sparse autoencoders (SAEs), including Top-$K$ variants, decompose dense neural activations into sparse, higher-dimensional representations, allowing individual latent features to be examined \cite{gao2025scaling}. While SAEs have been extensively studied in language models, their application to speech models and task-specific audio classifiers remains limited. For deepfake detection, two questions arise: whether spoof-associated features exhibit different activation patterns in correctly detected and missed deepfakes, and whether intervening on these features influences detector decisions.

We investigate these questions using Top-$K$ SAEs applied to intermediate representations of self-supervised speech encoders. In a WavLM-based detector, we identify four latent features associated with synthesis-related evidence, with activation patterns consistent with phase irregularities, prosodic artifacts, and spectral artifacts. Across English and Urdu, these features exhibit substantially lower activation in missed deepfakes than in correctly detected deepfakes, with activation ratios ranging from approximately $20\times$ to $4{,}500\times$ across features and comparisons. Their activation also remains comparatively low on authentic speech. We characterize this pattern as a \emph{representation deficit}, defined as reduced activation along latent directions associated with spoof detection. Rather than excluding linguistic and acoustic distribution shifts, this characterization examines how such shifts may manifest in the detector's internal representations.

To assess the functional relevance of these features, we conduct frozen latent interventions across WavLM and Wav2Vec~2.0, four languages (English, Urdu, Arabic, and German), and three synthesis architectures (Bark, XTTS-v1.1, and XTTS-v2). Without detector retraining or feature tuning on external data, targeted steering recovers $48.2\%$--$49.5\%$ of missed deepfakes on the Arabic and German MLAAD benchmarks, reaching $77.8\%$ for XTTS-v2. Conversely, counter-steering causes $27.1\%$--$27.4\%$ of correctly detected external deepfakes to be classified as authentic. These bidirectional interventions provide evidence that the identified features influence detector decisions beyond the primary discovery setting.

The main contributions of this work are as follows:

\begin{enumerate}
    \item \textbf{Mechanistic analysis of spoof-associated features:} We use Top-$K$ SAEs to identify and characterize four latent features associated with synthesis-related evidence in speech representations.

    \item \textbf{Characterization of the representation deficit:} We identify reduced activation of spoof-associated features in missed deepfakes and investigate its relationship to cross-lingual detection failures.

    \item \textbf{Bidirectional latent intervention:} We assess the causal influence of the identified features through targeted steering and counter-steering, demonstrating their role in both recovering missed deepfakes and inducing detection failures.

    \item \textbf{Multilingual and cross-generator evaluation:} We examine the generalizability of representation deficits and intervention effects across two speech encoders, the FLEURS and MLAAD datasets, four languages, and three synthesis architectures.
\end{enumerate}

\section{Related Work}

\subsection{Self-Supervised Speech Representations in Deepfake Detection}

Early speech anti-spoofing countermeasures relied on handcrafted time-frequency representations, such as Linear Frequency Cepstral Coefficients (LFCC) and Constant Q Cepstral Coefficients (CQCC), combined with Gaussian Mixture Models (GMMs) or Light Convolutional Neural Networks (LCNNs). Recent approaches increasingly use self-supervised learning (SSL) speech models, including Wav2Vec~2.0 and WavLM~\cite{10890563,chen2025robust}. Pre-trained on large unlabeled speech corpora through objectives such as masked prediction and acoustic denoising, these models learn representations of speech acoustics, speaker characteristics, and phonetic structure.

Despite their detection performance, SSL-based detectors remain difficult to interpret and vulnerable to unseen synthesis methods. Salvi \emph{et al.}~\cite{continualLearning} investigated continual learning through selective layer freezing, showing that intermediate transformer representations can retain temporal-acoustic artifacts while later classification layers specialize to known spoofing distributions. An attention-guided Mixture of Experts (MoE) architecture dynamically weights intermediate SSL representations to reduce dependence on individual layers~\cite{learningMOE}. Similarly, multi-level SSL feature fusion improves detection margins against modern neural vocoders~\cite{chen2025robust}. These approaches improve the use of SSL representations but do not identify the individual latent features responsible for detection decisions or explain why these representations may fail under distribution shift.

\subsection{Out-of-Distribution Generalization and Cross-Lingual Vulnerabilities}

Out-of-distribution (OOD) generalization remains a challenge in audio deepfake detection. Detectors achieving low Equal Error Rates (EER) on matched benchmarks such as ASVspoof often exhibit reduced performance on unseen synthesis architectures, acoustic conditions, and languages~\cite{10890563,10889022,11461835}.

Several studies address this limitation through optimization and representation regularization. Sharpness-aware minimization reduces sensitivity to unseen acoustic perturbations by flattening the empirical loss landscape~\cite{sharpness}. Non-semantic universal speech embeddings mitigate cross-lingual domain mismatch by reducing language-specific phonological information~\cite{nsr}. In multimedia forensics, generalized adversarial training constrains detector decision boundaries under synthetic distribution shifts~\cite{rtd}, while perceptual forgery-fidelity assessment characterizes manipulation traces across different synthesis qualities~\cite{deepFidelity}.

Cross-lingual detection failures are often attributed to phonetic and linguistic mismatch, including unfamiliar phonological inventories and prosodic patterns~\cite{11461835,kim25g_interspeech}. However, these explanations do not distinguish between insufficient representation of spoof evidence and ineffective use of existing evidence. Addressing this distinction requires examining how internal spoof-related representations differ between correctly detected and missed deepfakes.

\subsection{Mechanistic Interpretability and Sparse Autoencoders (SAEs)}

Mechanistic interpretability seeks to understand neural networks by identifying interpretable features and computational mechanisms within their internal representations. A central challenge is \emph{superposition}, where multiple features may share directions in a lower-dimensional activation space.

Sparse Autoencoders (SAEs) address this problem by reconstructing intermediate activations using an overcomplete dictionary of sparsely activated features. Scaling studies~\cite{gao2025scaling} and evaluation frameworks~\cite{makelov2025towards} examine the ability of SAEs, including Top-$K$ variants, to recover interpretable latent features. Matryoshka Sparse Autoencoders further investigate hierarchical feature organization across different levels of granularity~\cite{sparseAE}.

Feature consistency across independent training runs is another consideration in SAE analysis. Song \emph{et al.}~\cite{song-etal-2026-mechanistic} propose the Pairwise Dictionary Mean Correlation Coefficient (PW-MCC) to measure feature-level consistency. Their findings show that Top-$K$ SAEs can achieve substantial run-to-run alignment, but reconstruction quality and sparsity alone do not establish feature stability. SAE-derived features therefore require independent validation of their interpretability and functional relevance.

While SAEs have been widely studied in language models and computer vision, their application to speech models and acoustic forensics remains limited. Existing explanations for audio deepfake detectors primarily rely on post-hoc attribution methods, including Grad-CAM and spectrogram masking~\cite{10890861}. These methods identify input regions associated with predictions but do not directly characterize the latent features underlying detector decisions.

We use Top-$K$ SAEs to investigate OOD detection failures through class-conditional activation analysis, acoustic inspection, and controlled latent interventions. Rather than assuming that the identified features are canonical, we evaluate their forensic relevance through observational and intervention-based evidence across languages and synthesis conditions.

\section{Methodology}
\label{sec:methodology}

Our methodology consists of four stages: (i) audio preprocessing and detector configuration, (ii) layer-wise analysis of representation separability, (iii) sparse dictionary learning using Top-$K$ sparse autoencoders (SAEs), and (iv) bidirectional latent interventions to assess the functional relevance of identified features. The SAE analysis and intervention design draw on recent work in sparse dictionary learning and mechanistic interpretability~\cite{gao2025scaling,makelov2025towards}. 

\subsection{Audio Front-End and Foundation Model Architectures}
\label{sec:system_overview}

All audio signals $x(t)$ are converted to mono and resampled to $f_s = 16\,\mathrm{kHz}$. Each utterance is standardized to a duration of $4.0\,\mathrm{s}$, corresponding to $N_s = 64{,}000$ samples. Shorter recordings are reflection-padded, while longer recordings are truncated to a segment centered on the detected high-energy vocal region. This preprocessing is applied consistently across the English and Urdu cohorts.

Our primary experiments use the publicly available \texttt{DavidCombei/wavLM-base-Deepfake\_V2} detector. WavLM-based representations have demonstrated their effectiveness in audio deepfake detection~\cite{combei24_asvspoof,guo2024wavlm}. The architecture consists of a convolutional feature encoder followed by a Transformer encoder that produces contextualized frame-level representations:

\begin{equation}
\mathbf{H}^{(l)}
=
\left[
\mathbf{h}^{(l)}_1,
\dots,
\mathbf{h}^{(l)}_T
\right]
\in
\mathbb{R}^{T \times d},
\end{equation}

where $l$ denotes the Transformer layer, $T$ is the number of temporal frames, and $d$ is the hidden dimensionality. For WavLM-Base, $d=768$, and a $4.0\,\mathrm{s}$ input yields approximately $T=199$ frames. The detector maps these representations to binary real/fake logits.

Unless otherwise stated, mechanistic analyses and interventions are performed at Layer~8, selected through the layer-wise analysis described in Section~\ref{sec:mechanistic_analysis}. Detector parameters remain frozen throughout the intervention experiments; only the intermediate hidden representations are modified during inference.

To examine whether the observed representation--function relationship extends beyond WavLM, we additionally evaluate a Wav2Vec~2.0-based reference architecture using \texttt{facebook/wav2vec2-base}. Like WavLM, this architecture produces contextualized frame-level representations with $d=768$. Following the use of SSL representations with lightweight classifiers in audio deepfake detection~\cite{pascu24_interspeech}, we aggregate the terminal-layer representations through temporal mean pooling and map them to binary logits:

\begin{equation}
\mathbf{z}
=
\mathbf{W}_{\mathrm{cls}}
\left(
\frac{1}{T}
\sum_{t=1}^{T}
\mathbf{h}^{(12)}_t
\right)
+
\mathbf{b}_{\mathrm{cls}},
\end{equation}

where $\mathbf{W}_{\mathrm{cls}} \in \mathbb{R}^{2 \times 768}$ and $\mathbf{b}_{\mathrm{cls}} \in \mathbb{R}^{2}$ denote the classifier weights and bias, respectively. This reference architecture is used for cross-architecture validation, while the primary cross-lingual intervention experiments use the WavLM-based detector.

\subsection{Layer-wise Representation Analysis and Localization}
\label{sec:layer_rupture_method}

Before applying sparse dictionary learning, we identify the layers within the Transformer hierarchy at which cross-lingual representation disparities become most pronounced. Previous studies have shown that acoustic and linguistic information is distributed unevenly across the layers of self-supervised speech encoders~\cite{delafuente2024layerwise,he2025layerwise}. We investigate this distribution in the context of audio deepfake detection using two complementary geometric measures: Linear Centered Kernel Alignment (CKA) and normalized real--fake separability. CKA quantifies the similarity of representation geometry under a specified sample correspondence, whereas separability measures the distinction between bona fide and synthetic speech within each language. These diagnostics provide the basis for selecting the layers used for subsequent dictionary learning and mechanistic analysis.

\paragraph{Representation Extraction.}

Both WavLM-Base-Plus and Wav2Vec~2.0 contain 12 Transformer blocks and return a sequence of 13 hidden-state representations. Hidden-state index $l=0$ corresponds to the representation entering the Transformer blocks following feature extraction and encoder input processing, while indices $l=1,\ldots,12$ correspond to the outputs of the respective Transformer blocks. Throughout this study, Layer~$l$ refers to hidden-state index $l$.

For an utterance $i$ in an evaluation set $\mathcal{D}$, let

\begin{equation}
\mathbf{H}_i^{(l)}
=
\left[
\mathbf{h}_{i,1}^{(l)},
\dots,
\mathbf{h}_{i,T_i}^{(l)}
\right]
\in
\mathbb{R}^{T_i \times d}
\end{equation}

denote the sequence of frame-level activations extracted from hidden-state index $l\in\{0,1,\ldots,12\}$. Since utterances are represented as sequences of frame-level activations, we apply temporal mean pooling to obtain a fixed-dimensional representation for utterance-level geometric analysis:

\begin{equation}
\mathbf{x}_i^{(l)}
=
\frac{1}{T_i}
\sum_{t=1}^{T_i}
\mathbf{h}_{i,t}^{(l)}
\in
\mathbb{R}^{d}.
\end{equation}

Here, $T_i$ denotes the number of temporal frames and $d=768$ is the hidden dimensionality of both encoders. Temporal pooling provides a fixed-dimensional representation for comparing utterances across layers and languages. For a cohort of $N$ utterances, the pooled representations are stacked into an activation matrix:

\begin{equation}
\mathbf{X}^{(l)}
=
\left[
\mathbf{x}_1^{(l)},
\dots,
\mathbf{x}_N^{(l)}
\right]^{T}
\in
\mathbb{R}^{N \times d}.
\end{equation}

These matrices form the input to the subsequent geometric analyses. For consistency between representation extraction and inference-time interventions, Transformer block~$l$ is accessed through the zero-indexed module \texttt{encoder.layers[$l-1$]}, for $l\geq1$. Accordingly, the selected WavLM Layer~8 corresponds to hidden-state index~8 and the output of \texttt{encoder.layers[7]}, while the selected Wav2Vec~2.0 Layer~12 corresponds to the terminal Transformer representation.

\paragraph{Linear Centered Kernel Alignment.}

We use Linear CKA~\cite{kornblith2019similarity} to compare representation geometry across languages without requiring direct correspondence between individual feature dimensions. Its invariance to orthogonal transformations and isotropic scaling makes it suitable for comparing high-dimensional neural representations, although its estimates can be influenced by representation sampling~\cite{kang2025spectral}.

Let $\mathbf{X}^{(l)},\mathbf{Y}^{(l)} \in \mathbb{R}^{N \times d}$ denote activation matrices from two evaluation cohorts, such as English and Urdu synthetic speech. Their uncentered linear Gram matrices are

\begin{equation}
\mathbf{K}
=
\mathbf{X}^{(l)}
(\mathbf{X}^{(l)})^{T},
\qquad
\mathbf{L}
=
\mathbf{Y}^{(l)}
(\mathbf{Y}^{(l)})^{T}.
\end{equation}

Each Gram matrix captures pairwise inner products between utterance representations within its corresponding cohort. To remove the influence of the mean representation, we introduce the centering matrix

\begin{equation}
\mathbf{H}_c
=
\mathbf{I}_N
-
\frac{1}{N}
\mathbf{1}\mathbf{1}^{T},
\end{equation}

where $\mathbf{I}_N$ is the identity matrix and $\mathbf{1}$ is an $N$-dimensional vector of ones. The empirical Hilbert--Schmidt Independence Criterion (HSIC) is then computed as

\begin{equation}
\operatorname{HSIC}(\mathbf{K},\mathbf{L})
=
\frac{1}{(N-1)^2}
\operatorname{tr}
\left(
\mathbf{K}
\mathbf{H}_c
\mathbf{L}
\mathbf{H}_c
\right).
\end{equation}

HSIC measures the statistical dependence between the two representation sets through their centered Gram matrices. Linear CKA normalizes this quantity by the corresponding self-similarity terms:

\begin{equation}
\operatorname{CKA}(\mathbf{K},\mathbf{L})
=
\frac{
\operatorname{HSIC}(\mathbf{K},\mathbf{L})
}{
\sqrt{
\operatorname{HSIC}(\mathbf{K},\mathbf{K})
\operatorname{HSIC}(\mathbf{L},\mathbf{L})
}
}.
\end{equation}

Higher CKA values indicate greater agreement in the geometry of the representation sets, whereas lower values indicate weaker alignment. Tracking CKA across layers allows us to examine how representational similarity changes throughout the Transformer hierarchy. However, geometric similarity does not necessarily imply functional equivalence or comparable spoof-detection performance.

\paragraph{Real--Fake Separability.}

While CKA measures representational similarity, it does not quantify how effectively a layer distinguishes bona fide from synthetic speech. We therefore compute a normalized real--fake separability score independently for each language. The measure follows the geometric principle of evaluating inter-class separation relative to within-class variability~\cite{markou2024guiding}.

For class $c \in \{\mathrm{real},\mathrm{fake}\}$, let $\mathcal{D}_c$ denote the corresponding cohort and $N_c=|\mathcal{D}_c|$ its number of utterances. The class centroid at layer $l$ is

\begin{equation}
\boldsymbol{\mu}_c^{(l)}
=
\frac{1}{N_c}
\sum_{i \in \mathcal{D}_c}
\mathbf{x}_i^{(l)}.
\end{equation}

The centroid represents the mean utterance-level activation of the corresponding class. To account for the spread of representations around this centroid, we compute the within-class dispersion as the mean squared Euclidean distance:

\begin{equation}
\left(\sigma_c^{(l)}\right)^2 = \frac{1}{N_c} \sum_{i \in \mathcal{D}_c} \lVert \mathbf{x}_i^{(l)} - \boldsymbol{\mu}_c^{(l)} \rVert_2^2.
\end{equation}

The normalized real--fake separability score is then defined as

\begin{equation}
\mathcal{S}^{(l)} = \frac{\lVert \boldsymbol{\mu}_{\mathrm{fake}}^{(l)} - \boldsymbol{\mu}_{\mathrm{real}}^{(l)} \rVert_2}{\sqrt{\frac{1}{2}\left[\left(\sigma_{\mathrm{fake}}^{(l)}\right)^2 + \left(\sigma_{\mathrm{real}}^{(l)}\right)^2\right]}}.
\end{equation}

The numerator measures the Euclidean distance between the bona fide and synthetic centroids, while the denominator accounts for their within-class dispersion. This normalization distinguishes genuine class separation from differences arising solely from the scale or spread of the representations. A larger $\mathcal{S}^{(l)}$ therefore indicates stronger real--fake separation relative to within-class variability.

For each layer, we compute this score separately for the in-distribution English cohort and the target-language cohort, denoted by $\mathcal{S}_{\mathrm{EN}}^{(l)}$ and $\mathcal{S}_{\mathrm{target}}^{(l)}$, respectively. The cross-lingual separability gap is defined as

\begin{equation}
\Delta\mathcal{S}^{(l)}
=
\mathcal{S}_{\mathrm{EN}}^{(l)}
-
\mathcal{S}_{\mathrm{target}}^{(l)}.
\end{equation}

A positive $\Delta\mathcal{S}^{(l)}$ indicates stronger real--fake separation in English than in the target language, whereas values near zero indicate comparable separability. Unlike CKA, this measure directly examines the class-discriminative geometry within each language.

\paragraph{Layer Selection.}

We track $\Delta\mathcal{S}^{(l)}$ across the Transformer hierarchy to identify the layer at which the cross-lingual disparity is largest. The selected layer is formally defined as

\begin{equation}
l^{*}
=
\operatorname*{arg\,max}_{l \in \{0,\dots,12\}}
\Delta\mathcal{S}^{(l)}.
\end{equation}

For WavLM, the separability gap remains low across Layers~0--4 ($\leq 0.048$), increases through Layers~5--7, and reaches its maximum at Layer~8 ($\Delta\mathcal{S}^{(8)}=0.1851$). The gap decreases in subsequent layers. Layer~8 is therefore selected for dictionary learning and latent interventions, as it exhibits the largest observed cross-lingual separability disparity before the downstream classification stage.

For Wav2Vec~2.0, the separability gap remains near zero across Layers~4--10 ($|\Delta\mathcal{S}^{(l)}|<0.03$), with the largest disparity occurring at terminal Layer~12 ($\Delta\mathcal{S}^{(12)}=0.1527$). This layer is selected for the corresponding cross-architecture validation experiments.

These observations identify Layer~8 in WavLM and Layer~12 in Wav2Vec~2.0 as the respective locations for sparse dictionary learning and mechanistic analysis. The selection criterion localizes where cross-lingual separability differences are most pronounced but does not establish that these layers are the unique causal origins of detection failure. Their functional relevance is examined through the subsequent latent intervention experiments.

\subsection{Top-$K$ Sparse Autoencoder Formulation}
\label{sec:sae_formulation}

\paragraph{Sparse Dictionary Learning.}

Intermediate representations in self-supervised speech models may exhibit superposition and polysemanticity, whereby individual representation dimensions encode overlapping acoustic, phonetic, and speaker-related properties~\cite{elhage2022toy}. Analyzing individual dimensions of these dense representations may therefore provide limited insight into the factors underlying detector decisions.

To obtain a structured feature space for mechanistic analysis, we learn an overcomplete sparse dictionary using a Sparse Autoencoder (SAE). The SAE expands the $d=768$-dimensional hidden representation into $M=3{,}072$ latent features, yielding an overcompleteness ratio of $M/d=4$. Following the Top-$K$ SAE formulation~\cite{gao2025scaling}, we constrain the number of active features contributing to the reconstruction of each frame. This decomposition allows individual latent directions to be examined through activation analysis and targeted interventions without assuming that the learned features are fully disentangled.

\paragraph{Top-$K$ SAE Architecture.}

Let $\mathbf{h} \in \mathbb{R}^{d}$ denote a frame-level hidden representation extracted from the selected intervention layer. The SAE maps $\mathbf{h}$ to a sparse latent representation $\mathbf{z} \in \mathbb{R}^{M}$ and reconstructs the input as $\hat{\mathbf{h}} \in \mathbb{R}^{d}$.

The input is first centered using the learned decoder bias $\mathbf{b}_{\mathrm{dec}} \in \mathbb{R}^{d}$:

\begin{equation}
\tilde{\mathbf{h}}
=
\mathbf{h}
-
\mathbf{b}_{\mathrm{dec}}.
\end{equation}

The decoder bias acts as a shared reconstruction offset, allowing the dictionary to represent deviations from this offset. The centered representation is then projected into the overcomplete latent space:

\begin{equation}
\mathbf{a}_{\mathrm{pre}}
=
\mathbf{W}_{\mathrm{enc}}
\tilde{\mathbf{h}}
+
\mathbf{b}_{\mathrm{enc}},
\end{equation}

where $\mathbf{W}_{\mathrm{enc}} \in \mathbb{R}^{M \times d}$ and $\mathbf{b}_{\mathrm{enc}} \in \mathbb{R}^{M}$ denote the encoder weights and bias, respectively. Each coordinate of $\mathbf{a}_{\mathrm{pre}}$ represents the pre-activation of a learned latent feature.

To obtain non-negative feature activations, we apply a rectified linear activation:

\begin{equation}
\mathbf{a}
=
\operatorname{ReLU}
\left(
\mathbf{a}_{\mathrm{pre}}
\right).
\end{equation}

Sparsity is imposed by retaining only the $K=32$ largest positive activations:

\begin{equation}
\mathbf{z}
=
\operatorname{TopK}_{K}
\left(
\mathbf{a}
\right).
\end{equation}

The Top-$K$ operator preserves the values of the selected coordinates and sets the remaining coordinates to zero. Unlike an $L_1$ penalty, which indirectly encourages sparsity and can shrink active feature magnitudes, Top-$K$ directly constrains the number of active features~\cite{gao2025scaling}. The resulting representation satisfies

\begin{equation}
\|\mathbf{z}\|_0 \leq K = 32, \qquad \frac{K}{M} = \frac{32}{3{,}072} \approx 1.04\%.
\end{equation}

Thus, the activation density is at most $1.04\%$ per frame, corresponding to at least $98.96\%$ inactive dictionary features. Fewer than $K$ features may be active when fewer than $K$ positive pre-activations are available.

The decoder reconstructs the hidden representation as a weighted sum of the active dictionary atoms:

\begin{equation}
\begin{aligned}
\hat{\mathbf{h}}
&=
\mathbf{W}_{\mathrm{dec}}
\mathbf{z}
+
\mathbf{b}_{\mathrm{dec}} \\
&=
\sum_{j \in \mathcal{K}}
z_j
\mathbf{w}_{\mathrm{dec},j}
+
\mathbf{b}_{\mathrm{dec}},
\end{aligned}
\end{equation}

where $\mathcal{K}=\{j:z_j>0\}$ denotes the active feature set, with $|\mathcal{K}|\leq K$. The decoder matrix $\mathbf{W}_{\mathrm{dec}}\in\mathbb{R}^{d\times M}$ contains the learned dictionary atoms, and $\mathbf{w}_{\mathrm{dec},j}\in\mathbb{R}^{d}$ denotes its $j$-th column. Each activation $z_j$ determines the contribution of the corresponding decoder direction to the reconstructed representation.

To control scale ambiguity between latent activations and decoder atoms, we constrain each decoder atom to unit Euclidean norm:

\begin{equation}
\left\Vert
\mathbf{w}_{\mathrm{dec},j}
\right\Vert_2
=
1,
\qquad
\forall j \in \{1,\ldots,M\}.
\end{equation}

This constraint prevents differences in decoder norms from arbitrarily rescaling feature activations and provides a consistent basis for the subsequent latent interventions.

\paragraph{Training Objective and Dead-Latent Prevention.}

The SAE parameters
$\theta=\{\mathbf{W}_{\mathrm{enc}},
\mathbf{b}_{\mathrm{enc}},
\mathbf{W}_{\mathrm{dec}},
\mathbf{b}_{\mathrm{dec}}\}$
are optimized using frame-level activations extracted from the frozen detector backbone. For a mini-batch of $B$ activation vectors, the primary objective is the mean squared reconstruction error:

\begin{equation}
\mathcal{L}_{\mathrm{MSE}}
=
\frac{1}{B}
\sum_{i=1}^{B}
\left\Vert
\mathbf{h}_i
-
\hat{\mathbf{h}}_i
\right\Vert_2^2.
\end{equation}

This objective encourages the sparse dictionary to preserve information contained in the original hidden representations while limiting the number of active features through the Top-$K$ constraint.

A limitation of Top-$K$ training is the emergence of dead latents, which are rarely or never selected and consequently receive insufficient gradient updates. To mitigate this problem, we incorporate an auxiliary recovery objective following existing SAE training strategies~\cite{gao2025scaling,makelov2025towards}. A latent is considered inactive if it has not participated in Top-$K$ selection over the preceding $10^5$ training tokens.

For each input, the reconstruction residual is computed as

\begin{equation}
\mathbf{e}_i
=
\mathbf{h}_i
-
\hat{\mathbf{h}}_i.
\end{equation}

The auxiliary objective encourages inactive dictionary features to reconstruct information not captured by the primary active feature set. Among the inactive features, up to $K_{\mathrm{aux}}=32$ features with the largest auxiliary activations are selected for residual reconstruction. This provides an additional training signal to inactive features, allowing them to participate in subsequent reconstructions.

The total training objective combines the primary reconstruction loss and the auxiliary recovery loss:

\begin{equation}
\mathcal{L}_{\mathrm{total}}
=
\mathcal{L}_{\mathrm{MSE}}
+
\beta
\mathcal{L}_{\mathrm{aux}},
\end{equation}

where $\beta=0.05$ controls the contribution of the auxiliary objective. The SAE is optimized using Adam with a learning rate of $\eta=3\times10^{-4}$. The learning rate is linearly increased during the first $5\%$ of optimization steps and subsequently annealed using a cosine schedule.

\subsection{Forensic Feature Discovery and Acoustic Attribution}
\label{sec:circuit_discovery_method}

The trained SAE provides an overcomplete dictionary of $M=3{,}072$ latent directions that may encode diverse acoustic, phonetic, speaker-related, and recording characteristics. To identify directions associated with synthetic speech, we employ a two-stage attribution protocol combining class-conditional activation statistics with time-frequency inspection. The statistical analysis identifies candidate forensic features, while acoustic inspection examines the recurring signal characteristics associated with their activation.

\paragraph{Feature Attribution Metrics.}

We compute two complementary metrics on held-out validation cohorts of bona fide speech ($\mathcal{D}_{\mathrm{real}}$) and synthetic speech ($\mathcal{D}_{\mathrm{fake}}$).

The first metric, the Spoof Specificity Index ($S_j$), quantifies the extent to which feature $j$ preferentially activates on synthetic speech:

\begin{equation}
S_j =
\frac{
\mathbb{E}_{\mathbf{x}\in\mathcal{D}_{\mathrm{fake}}}
\left[z_j(\mathbf{x})\right]
}{
\mathbb{E}_{\mathbf{x}\in\mathcal{D}_{\mathrm{fake}}}
\left[z_j(\mathbf{x})\right]
+
\mathbb{E}_{\mathbf{x}\in\mathcal{D}_{\mathrm{real}}}
\left[z_j(\mathbf{x})\right]
+\epsilon
},
\end{equation}

where $z_j(\mathbf{x})$ denotes the mean activation of feature $j$ across all frames of utterance $\mathbf{x}$, and $\epsilon=10^{-8}$ prevents division by zero. For features with appreciable activation, values near $0.5$ indicate comparable mean activation magnitudes across the two classes, whereas values approaching $1.0$ indicate preferential activation on synthetic speech.

Although a feature may exhibit high spoof specificity, it may activate on only a small number of utterances. We therefore introduce Activation Prevalence ($\mathcal{P}_j$), which measures the proportion of utterances within a cohort that produce a non-zero feature activation:

\begin{equation}
\mathcal{P}_j(\mathcal{D})
=
\frac{1}{|\mathcal{D}|}
\sum_{i=1}^{|\mathcal{D}|}
\mathbb{I}
\left[z_j(\mathbf{x}_i)>0\right],
\end{equation}

where $\mathbb{I}[\cdot]$ denotes the indicator function. Unlike $S_j$, which measures relative activation magnitude across classes, $\mathcal{P}_j$ measures how frequently a feature is activated within a cohort. Together, these metrics distinguish consistently occurring spoof-associated features from rare or weakly selective directions.

\paragraph{Forensic Feature Selection.}

A dictionary feature is selected for subsequent mechanistic analysis if it satisfies both the spoof specificity and activation prevalence constraints:

\begin{equation}
S_j \geq 0.99
\quad \text{and} \quad
\mathcal{P}_j(\mathcal{D}_{\mathrm{fake}})
\geq 10.0\%.
\end{equation}

The specificity threshold restricts selection to features exhibiting strong preferential activation on synthetic speech, while the prevalence threshold excludes features whose selectivity is supported by relatively few utterances. Applying these criteria to the held-out validation cohorts reduces the $3{,}072$ dictionary features to a set of four forensic directions:

\begin{equation}
\mathcal{C}
=
\{177,1192,2216,2573\}.
\end{equation}

The selected features exhibit strong spoof specificity and sufficient activation prevalence for subsequent intervention experiments. Features with $S_j<0.85$ exhibit comparatively weak spoof selectivity, while those with $\mathcal{P}_j(\mathcal{D}_{\mathrm{fake}})<2\%$ are considered too infrequent for reliable feature-level analysis.

\paragraph{Acoustic Attribution.}

To characterize the acoustic properties associated with each selected feature, we employ a maximum-activation example analysis. For each feature $j\in\mathcal{C}$, we extract the top-$50$ highest-activating audio frames across the evaluation datasets. The corresponding audio segments are examined using time-aligned narrow-band spectrograms, fundamental-frequency ($F_0$) trajectories estimated through pYIN, and instantaneous phase trajectories obtained through phase unwrapping. These complementary representations allow us to examine spectral structure, pitch variation, and phase behavior around highly activating frames.

The acoustic patterns associated with the four selected features are described below.

\begin{enumerate}
    \item \textbf{Feature \#177: Phase Inconsistency and Glottal-Pulse Jitter.}
    High activations frequently coincide with synthetic frame boundaries and pitch-synchronous glottal closure instants (GCIs). The corresponding regions exhibit localized phase discontinuities and high-frequency spectral irregularities, consistent with fine-grained temporal inconsistencies in synthetic speech.

    \item \textbf{Feature \#2216: Prosodic Over-Smoothing.}
    High activations occur predominantly in prolonged voiced vowel segments with comparatively flat $F_0$ trajectories and reduced local pitch variation. These observations are consistent with prosodic over-smoothing, including reduced natural pitch jitter and amplitude variation.

    \item \textbf{Feature \#1192: Periodic High-Frequency Spectral Artifacts.}
    Highly activating regions exhibit recurring spectral ridges, particularly within the $4$--$8\,\mathrm{kHz}$ frequency band. These periodic structures are consistent with artifacts associated with neural waveform upsampling, including checkerboard-like patterns arising from stride--kernel interactions in transposed convolutional decoders.

    \item \textbf{Feature \#2573: High-Frequency Spectral Roll-Off.}
    High activations occur in utterances exhibiting pronounced spectral power roll-off within the $6$--$8\,\mathrm{kHz}$ frequency range, approaching the Nyquist limit. This behavior is consistent with high-frequency reconstruction limitations, resampling, or codec-related characteristics.
\end{enumerate}

The resulting feature set provides a compact representation of spoof-associated directions within Layer~8 of the WavLM detector. The acoustic attribution analysis characterizes recurring signal properties associated with these directions, while the subsequent latent intervention experiments evaluate their causal influence on detector decisions. These acoustic associations are treated as empirical interpretations rather than evidence that each feature exclusively represents a single acoustic phenomenon.

\subsection{The Representation Deficit Formalism}
\label{sec:representation_deficit_method}

To investigate why self-supervised audio deepfake detectors degrade under out-of-distribution (OOD) conditions, we formalize two alternative hypotheses concerning cross-lingual detection failure: the \textit{Phonetic Confusion Hypothesis} and the \textit{Representation Deficit Hypothesis}. The former examines whether unfamiliar linguistic characteristics spuriously activate spoof-associated features, while the latter examines whether these features exhibit insufficient activation on target-language synthetic speech.

\paragraph{Alternative Failure Hypotheses.}

Let $\mathcal{D}_{\mathrm{real}}^{\mathrm{src}}$ and
$\mathcal{D}_{\mathrm{fake}}^{\mathrm{src}}$ denote bona fide and synthetic speech from the source language (English), respectively. Similarly, let $\mathcal{D}_{\mathrm{real}}^{\mathrm{tgt}}$ and $\mathcal{D}_{\mathrm{fake}}^{\mathrm{tgt}}$ denote the corresponding cohorts from the unseen target language (Urdu). For any forensic feature $j \in \mathcal{C}$, we define its mean activation over cohort $\mathcal{D}$ as

\begin{equation}
\bar{z}_j(\mathcal{D})
=
\mathbb{E}_{\mathbf{x} \in \mathcal{D}}
\left[
z_j(\mathbf{x})
\right],
\end{equation}

where $z_j(\mathbf{x})$ denotes the temporally averaged activation of feature $j$ for utterance $\mathbf{x}$. This quantity allows us to compare feature activation across languages, speech classes, and detection outcomes.

\textbf{Phonetic Confusion Hypothesis.}
Cross-lingual detection failures are often associated with differences in phonetic inventories and prosodic structures between source and target languages~\cite{11461835,kim25g_interspeech}. Under the phonetic confusion hypothesis, unfamiliar linguistic characteristics may spuriously activate latent directions associated with synthetic speech. If these activations influence the detector's output, genuine target-language speech may be incorrectly classified as synthetic. This hypothesis predicts two observable conditions:

\begin{align}
\bar{z}_j\left(
\mathcal{D}_{\mathrm{real}}^{\mathrm{tgt}}
\right)
&\gg
\bar{z}_j\left(
\mathcal{D}_{\mathrm{real}}^{\mathrm{src}}
\right)
\approx 0,
\label{eq:phonetic_confusion_1}
\\
\mathrm{FPR}\left(
\mathcal{D}_{\mathrm{real}}^{\mathrm{tgt}}
\right)
&>
\mathrm{FPR}\left(
\mathcal{D}_{\mathrm{real}}^{\mathrm{src}}
\right),
\label{eq:phonetic_confusion_2}
\end{align}

where $\mathrm{FPR}$ denotes the false-positive rate on bona fide speech. The first condition predicts elevated activation of spoof-associated features on genuine target-language speech, while the second predicts a corresponding increase in false alarms. Together, these conditions characterize a failure mechanism in which unfamiliar linguistic characteristics are mistaken for evidence of synthesis.

\textbf{Representation Deficit Hypothesis.}
An alternative explanation is that the detector exhibits insufficient activation of forensic features when processing OOD synthetic speech. Rather than genuine speech spuriously activating these directions, synthetic utterances may fail to produce the feature activations associated with successful spoof detection.

Let $\mathrm{TP}$ and $\mathrm{FN}$ denote the subsets of correctly and incorrectly classified synthetic utterances from the target-language cohort, respectively. The representation deficit hypothesis predicts

\begin{align}
\bar{z}_j(\mathrm{FN})
&\approx
\bar{z}_j\left(
\mathcal{D}_{\mathrm{real}}^{\mathrm{tgt}}
\right)
\approx 0,
\label{eq:rep_deficit_1}
\\
\bar{z}_j(\mathrm{TP})
&\gg
\bar{z}_j(\mathrm{FN}).
\label{eq:rep_deficit_2}
\end{align}

Under this hypothesis, bona fide speech remains largely inactive along the identified forensic directions, while missed synthetic utterances exhibit substantially weaker activation than correctly detected synthetic speech. This pattern indicates that the internal representations of false negatives lack sufficient activation along the identified spoof-associated directions before reaching the final classification stage.

We refer to this localized reduction in forensic feature activation as a \emph{representation deficit}. This definition does not imply that all forensic information is absent from the hidden representation. Instead, it characterizes insufficient activation within the specific latent directions identified through the feature discovery protocol.

\paragraph{Quantifying the Representation Deficit.}

To quantify the difference in forensic feature activation between correctly detected and missed synthetic utterances, we define the \textit{Feature Disparity Ratio} (FDR) for each feature $j \in \mathcal{C}$ as

\begin{equation}
\mathcal{D}_j
=
\frac{
    \bar{z}_j(\mathrm{TP})
}{
    \bar{z}_j(\mathrm{FN})+\epsilon
},
\label{eq:feature_disparity_ratio}
\end{equation}

where $\bar{z}_j(\mathrm{TP})$ and $\bar{z}_j(\mathrm{FN})$ denote the mean activations of feature $j$ over the true-positive and false-negative subsets, respectively, and $\epsilon=10^{-8}$ provides numerical stability when false-negative activations approach zero.

For features with appreciable activation, a value of $\mathcal{D}_j \approx 1$ indicates comparable activation magnitudes in correctly detected and missed synthetic utterances, providing little evidence of a feature-level representation deficit. Values of $\mathcal{D}_j \gg 1$ indicate substantially stronger activation in correctly detected synthetic speech, consistent with the representation deficit hypothesis. Conversely, $\mathcal{D}_j<1$ indicates weaker activation in true positives than in false negatives.

The disparity ratio provides a relative measure of feature activation differences across detection outcomes. However, large ratios may arise when false-negative activations approach zero, even if true-positive activations are small. We therefore interpret the ratio alongside the absolute activation magnitudes and activation prevalence of each feature.

The Feature Disparity Ratio is used as an observational diagnostic rather than direct evidence of causality. To assess the functional relevance of the observed deficits, we subsequently intervene on the identified latent directions and examine whether increasing their activation recovers false negatives and whether suppressing their activation induces detection failures.

\subsection{Bidirectional Causal Intervention Framework}
\label{sec:causal_framework_method}

While observational analyses establish associations between forensic feature activation and classification outcomes, they do not determine whether these features influence downstream decisions. To examine their causal relevance, we introduce an inference-time intervention framework that modifies intermediate representations while keeping all detector parameters frozen. The framework evaluates whether strengthening forensic directions can recover missed deepfakes and whether opposing or removing these directions can impair previously successful detections.

\paragraph{Inference-Time Activation Intervention.}

Let $\mathbf{h}_t \in \mathbb{R}^{d}$ denote the hidden representation at temporal frame $t$ of the selected intervention layer $l$ (Layer~8 for WavLM and Layer~12 for Wav2Vec~2.0). For a target feature $j$ with unit-norm decoder atom $\mathbf{w}_{\mathrm{dec},j}\in\mathbb{R}^{d}$, we define an additive intervention as

\begin{equation}
\tilde{\mathbf{h}}_t
=
\mathbf{h}_t
+
\alpha
\mathbf{w}_{\mathrm{dec},j},
\label{eq:addition_intervention}
\end{equation}

where $\alpha\in\mathbb{R}$ controls the magnitude and direction of the intervention. Positive values of $\alpha$ strengthen the selected dictionary direction, whereas negative values apply counter-steering in the opposite direction. Since each decoder atom has unit Euclidean norm, the magnitude of the perturbation at each frame is $|\alpha|$.

The intervention is applied uniformly across temporal frames, producing the modified representation sequence

\begin{equation}
\tilde{\mathbf{H}}
=
\left[
\tilde{\mathbf{h}}_1,
\dots,
\tilde{\mathbf{h}}_T
\right].
\end{equation}

This sequence is propagated through the remaining model layers and classification head. All detector parameters, denoted collectively by $\Theta$, remain frozen, ensuring that changes in classification outcomes arise from the representation intervention rather than parameter updates.

For binary classification, we define the decision margin as the difference between the fake and real logits:

\begin{equation}
z_{\mathrm{diff}}
=
z_{\mathrm{fake}}
-
z_{\mathrm{real}}.
\end{equation}

Positive values indicate a prediction of synthetic speech, while negative values indicate a prediction of bona fide speech. We quantify the effect of an intervention through the change in this margin:

\begin{equation}
\Delta z
=
\left(z_{\mathrm{diff}}\right)_{\mathrm{intervened}}
-
\left(z_{\mathrm{diff}}\right)_{\mathrm{baseline}}.
\label{eq:logit_shift}
\end{equation}

A positive $\Delta z$ indicates increased evidence for the synthetic class, whereas a negative value indicates reduced evidence. A classification transition is recorded when the intervention changes the sign of the decision margin:

\begin{equation}
\operatorname{sign}
\left[
\left(z_{\mathrm{diff}}\right)_{\mathrm{intervened}}
\right]
\neq
\operatorname{sign}
\left[
\left(z_{\mathrm{diff}}\right)_{\mathrm{baseline}}
\right].
\label{eq:classification_flip}
\end{equation}

The logit shift captures changes in classification evidence even when the intervention does not alter the predicted class, while the classification transition measures whether the perturbation is sufficient to change the detector's decision.

\paragraph{Three-Pillar Validation Protocol.}

We organize the empirical validation into three complementary pillars that examine observational associations and the functional relevance of the identified forensic features.

\textbf{Pillar 1: Observational Representation Audit.}
We examine the unperturbed activation statistics of the four selected forensic features across bona fide speech, true positives, and false negatives. This analysis tests whether missed synthetic utterances exhibit reduced forensic feature activation, characterized by $\mathcal{D}_j\gg1$, while bona fide speech remains weakly activated along the same directions. The observational audit establishes the empirical basis for the subsequent interventions but does not independently establish causality.

\textbf{Pillar 2: Causal Sufficiency through Addition Steering.}
We test whether strengthening a forensic direction in false-negative utterances is sufficient to restore correct classification without retraining the detector. For the primary intervention analysis, we apply Equation~\eqref{eq:addition_intervention} using Feature~\#177:

\begin{equation}
\tilde{\mathbf{h}}_t
=
\mathbf{h}_t
+
\alpha
\mathbf{w}_{\mathrm{dec},177},
\qquad
\alpha>0.
\end{equation}

The intervention effect is evaluated using the False-Negative Recovery Rate:

\begin{equation}
\mathcal{R}_{\mathrm{FN}}
=
\frac{
N_{\mathrm{FN}\rightarrow\mathrm{Fake}}
}{
N_{\mathrm{FN}}
}
\times100\%,
\label{eq:fn_recovery_rate}
\end{equation}

where $N_{\mathrm{FN}}$ denotes the number of baseline false negatives and $N_{\mathrm{FN}\rightarrow\mathrm{Fake}}$ denotes the number of these utterances correctly classified as synthetic following intervention.

A high recovery rate indicates that strengthening the selected direction can provide sufficient additional classification evidence to recover missed deepfakes. It also establishes that the downstream detector remains responsive to the intervened direction despite its reduced natural activation in false-negative utterances.

\textbf{Pillar 3: Causal Contribution through Counter-Steering and Activation-Scaled Subtraction.}
To complement addition steering, we examine whether
opposing a forensic direction or removing its naturally
occurring decoded contribution reduces the detector's
evidence for synthetic speech on previously correctly
detected deepfakes. We consider two intervention modalities.

First, directional counter-steering applies a fixed
perturbation opposite to the selected decoder direction:

\begin{equation}
\tilde{\mathbf{h}}_t
=
\mathbf{h}_t
-
\alpha
\mathbf{w}_{\mathrm{dec},177},
\qquad
\alpha>0.
\end{equation}

This intervention tests whether opposing the forensic direction reduces the decision margin supporting the synthetic class. However, because its magnitude is independent of the feature's natural activation, counter-steering does not necessarily correspond to
removing the feature's existing decoded contribution.

Second, activation-scaled decoded-contribution subtraction removes the SAE-estimated contribution of Feature~\#177 according to its original activation at each temporal frame:

\begin{equation}
\tilde{\mathbf{h}}_t
=
\mathbf{h}_t
-
z_{177,t}
\mathbf{w}_{\mathrm{dec},177},
\label{eq:exact_latent_zeroing}
\end{equation}

where $z_{177,t}$ denotes the natural activation of Feature~\#177 at frame $t$. Unlike fixed directional counter-steering, this intervention is conditioned on the feature's existing activation and subtracts only its estimated decoded contribution from the original hidden representation.

To clarify this operation, the original hidden representation can be expressed as

\begin{equation}
\mathbf{h}_t
=
\mathbf{W}_{\mathrm{dec}}\mathbf{z}_t
+
\mathbf{b}_{\mathrm{dec}}
+
\mathbf{e}_t,
\end{equation}

where $\mathbf{e}_t$ denotes the SAE reconstruction
residual. Substituting this decomposition into
Equation~\eqref{eq:exact_latent_zeroing} gives

\begin{equation}
\tilde{\mathbf{h}}_t
=
\sum_{k\neq177}
z_{k,t}\mathbf{w}_{\mathrm{dec},k}
+
\mathbf{b}_{\mathrm{dec}}
+
\mathbf{e}_t.
\end{equation}

Thus, the intervention removes the selected feature's estimated decoded contribution while preserving the remaining original dictionary contributions and the reconstruction residual. However, because SAE decoder directions need not be orthogonal and the Top-$K$
encoder is nonlinear, subtracting this contribution does not guarantee that re-encoding the modified representation yields a zero activation for Feature~\#177.

Both interventions operate on the output of Transformer block~8, corresponding to hidden-state index~8. Given the unit-norm decoder direction, their frame-level
perturbation magnitudes are

\begin{equation}
\begin{aligned}
\left\lVert \delta\mathbf{h}_t^{\mathrm{fixed}} \right\rVert_2 &= \alpha, \\
\left\lVert \delta\mathbf{h}_t^{\mathrm{scaled}} \right\rVert_2 &= z_{177,t}.
\end{aligned}
\end{equation}

Fixed counter-steering therefore modifies every temporal frame with the same magnitude, whereas activation-scaled subtraction modifies only frames with non-zero feature
activation, with perturbation strength determined by the original SAE coefficient. The two interventions are consequently not matched in perturbation magnitude or temporal coverage.

A reduction in the synthetic-class decision margin or a transition from true positive to false negative under fixed counter-steering establishes sensitivity to perturbations along the selected decoder direction. Activation-scaled subtraction, in contrast, assesses
the functional contribution of the naturally occurring decoded feature component. Differences between their outcomes must be interpreted in light of their distinct
perturbation magnitudes and temporal coverage, rather than attributed solely to feature redundancy or representation structure.

Together, the three pillars distinguish observational association from intervention-based evidence. The first characterizes the representation deficit, the second tests whether strengthening forensic directions can recover missed detections, and the third distinguishes sensitivity to directional perturbations from dependence on naturally occurring decoded feature contributions.

\paragraph{Closed-Form Linear Transmission in Wav2Vec~2.0.}

For the Wav2Vec~2.0 reference architecture, the intervention is applied to the terminal Layer~12 representation immediately before temporal mean pooling and linear classification. Unlike interventions at intermediate Transformer layers, this configuration permits an analytical characterization of how the perturbation affects the classifier output.

Let

\begin{equation}
\bar{\mathbf{h}}
=
\frac{1}{T}
\sum_{t=1}^{T}
\mathbf{h}_t^{(12)}
\end{equation}

denote the temporally pooled representation. The linear classification head is parameterized by the weight matrix $\mathbf{W}_{\mathrm{cls}}\in\mathbb{R}^{2\times d}$ and bias vector $\mathbf{b}_{\mathrm{cls}}\in\mathbb{R}^{2}$.

Let

\begin{equation}
\mathbf{w}_{\Delta}
\triangleq
\mathbf{w}_{\mathrm{fake}}
-
\mathbf{w}_{\mathrm{real}}
\in\mathbb{R}^{d}
\end{equation}

denote the differential classification vector, where $\mathbf{w}_{\mathrm{fake}}$ and $\mathbf{w}_{\mathrm{real}}$ are the weight vectors associated with the synthetic and bona fide classes, respectively. The baseline decision margin is therefore

\begin{equation}
z_{\mathrm{diff}}
=
\mathbf{w}_{\Delta}^{T}
\bar{\mathbf{h}}
+
\left(
b_{\mathrm{fake}}
-
b_{\mathrm{real}}
\right).
\label{eq:w2v_baseline_logit}
\end{equation}

When the additive intervention in Equation~\eqref{eq:addition_intervention} is applied uniformly across all temporal frames, the modified pooled representation becomes

\begin{equation}
\begin{aligned}
\tilde{\bar{\mathbf{h}}}
&=
\frac{1}{T}
\sum_{t=1}^{T}
\left(
\mathbf{h}_t^{(12)}
+
\alpha\mathbf{w}_{\mathrm{dec},j}
\right)\\
&=
\bar{\mathbf{h}}
+
\alpha\mathbf{w}_{\mathrm{dec},j}.
\end{aligned}
\end{equation}

Since the same perturbation is applied to every frame, temporal mean pooling preserves its magnitude and direction. The classifier bias remains unchanged and cancels when computing the difference between the intervened and baseline decision margins. The theoretical logit shift is therefore

\begin{align}
\Delta z_{\mathrm{theory}}(\alpha)
&=
\mathbf{w}_{\Delta}^{T}
\left(
\bar{\mathbf{h}}
+
\alpha\mathbf{w}_{\mathrm{dec},j}
\right)
-
\mathbf{w}_{\Delta}^{T}
\bar{\mathbf{h}}
\nonumber\\
&=
\alpha
\left(
\mathbf{w}_{\Delta}^{T}
\mathbf{w}_{\mathrm{dec},j}
\right).
\label{eq:linear_transmission_proof}
\end{align}

Equation~\eqref{eq:linear_transmission_proof} establishes that, under the specified mean-pooling and linear classification architecture, the logit shift is proportional to the intervention magnitude and the projection of the selected decoder direction onto the differential classifier weight. A positive projection increases the synthetic-class decision margin under positive steering, whereas a negative projection decreases it.

We quantify empirical agreement with this analytical prediction using the Deficit Sensitivity Ratio (DSR):

\begin{equation}
\mathrm{DSR}
=
\frac{
\Delta z_{\mathrm{empirical}}(\alpha)
}{
\Delta z_{\mathrm{theory}}(\alpha)
},
\qquad
\Delta z_{\mathrm{theory}}(\alpha)\neq0.
\label{eq:dsr}
\end{equation}

A DSR approaching $1.00$ indicates agreement between the empirical and theoretical logit shifts, while deviations from unity indicate disagreement with the predicted linear response. Under the stated architecture and intervention conditions, the expected DSR is exactly one, subject to numerical precision.

This analytical relationship provides a reference for validating the intervention mechanism in Wav2Vec~2.0. It also distinguishes the directly predictable effects of terminal-layer interventions from the potentially nonlinear transmission of interventions applied at intermediate Transformer layers, as in the WavLM detector.

\section{Results and Analysis}

\subsection{Baseline Performance and the Cross-Lingual Generalization Gap}
\label{sec:baseline_results}

We first evaluate the frozen WavLM-based detector to establish its baseline performance before examining its internal representations. The evaluation comprises two settings: (i) the \emph{discovery} setting, consisting of English and Urdu speech, and (ii) the \emph{external} setting, consisting of Arabic and German synthetic speech from MLAAD and corresponding bona fide speech from FLEURS. Table~\ref{tab:baseline_performance} summarizes the detection performance across languages and synthesis architectures.

\begin{table*}[t]
\centering
\caption{Baseline detection performance of the frozen WavLM-based detector across languages and synthesis architectures.}
\label{tab:baseline_performance}
\renewcommand{\arraystretch}{1.15}
\setlength{\tabcolsep}{4pt}

\resizebox{\textwidth}{!}{%
\begin{tabular}{lllrrrrrrr}
\toprule
\textbf{Language} &
\textbf{Dataset} &
\textbf{Generator} &
\textbf{Real/Fake} &
\textbf{Accuracy (\%)} &
\textbf{Recall (\%)} &
\textbf{FN} &
\textbf{FNR (\%)} &
\textbf{Specificity (\%)} &
\textbf{EER (\%)} \\
\midrule

English
& Discovery
& In-distribution mix
& 1,000/1,000
& 98.15
& 96.70
& 33
& 3.30
& 99.60
& 0.65 \\

Urdu
& Discovery
& Cross-lingual mix
& 1,000/1,000
& 93.45
& 87.30
& 127
& 12.70
& 99.60
& 1.00 \\

\midrule

\multirow{5}{*}{Arabic}
& FLEURS
& --
& 1,000/0
& --
& --
& --
& --
& 99.60
& -- \\

& MLAAD
& Bark
& 0/1,000
& --
& 69.60
& 304
& 30.40
& --
& -- \\

& MLAAD
& XTTS-v1
& 0/1,000
& --
& 69.40
& 306
& 30.60
& --
& -- \\

& MLAAD
& XTTS-v2
& 0/1,000
& --
& 82.20
& 178
& 17.80
& --
& -- \\

\cmidrule(lr){2-10}

& \textit{Aggregate}
& \textit{All generators}
& 1,000/3,000
& 80.20
& 73.73
& 788
& 26.27
& 99.60
& 1.84 \\

\midrule

\multirow{5}{*}{German}
& FLEURS
& --
& 1,000/0
& --
& --
& --
& --
& 99.60
& -- \\

& MLAAD
& Bark
& 0/1,000
& --
& 59.50
& 405
& 40.50
& --
& -- \\

& MLAAD
& XTTS-v1
& 0/1,000
& --
& 78.60
& 214
& 21.40
& --
& -- \\

& MLAAD
& XTTS-v2
& 0/1,000
& --
& 85.60
& 144
& 14.40
& --
& -- \\

\cmidrule(lr){2-10}

& \textit{Aggregate}
& \textit{All generators}
& 1,000/3,000
& 80.83
& 74.57
& 763
& 25.43
& 99.60
& 1.76 \\

\bottomrule
\end{tabular}%
}

\vspace{0.1cm}

\begin{flushleft}
\footnotesize
\textit{Note:} FN denotes the number of false negatives, 
and FNR denotes the false-negative rate. Each external 
language comprises 1,000 bona fide utterances from FLEURS 
and 3,000 synthetic utterances from MLAAD, distributed 
equally across three generators. Generator-specific recall 
and FNR are computed on synthetic-only cohorts, while 
aggregate accuracy and EER are computed using both speech 
classes. All evaluations use the frozen detector.
\end{flushleft}
\end{table*}

\paragraph{Cross-Lingual and Cross-Generator Detection Degradation.}

Under matched English conditions, the detector achieves an accuracy of $98.15\%$, an AUC of $99.96\%$, and an EER of $0.65\%$. In zero-shot transfer to Urdu, the FNR increases from $3.30\%$ to $12.70\%$, corresponding to an absolute increase of $9.40$ percentage points. This degradation becomes more pronounced on the external Arabic and German cohorts, where the aggregate FNR reaches $26.27\%$ and $25.43\%$, respectively.

The generator-wise evaluation further examines whether the observed degradation is restricted to a particular synthesis architecture. As shown in Table~\ref{tab:baseline_performance}, elevated false-negative rates occur across all three evaluated generators in both external languages. However, the magnitude of degradation varies considerably. XTTS-v2 consistently exhibits the lowest miss rates, whereas XTTS-v1 produces the highest FNR in Arabic and Bark produces the highest FNR in German. The latter reaches $40.50\%$, with 405 of 1,000 synthetic utterances missed. These findings establish that the observed generalization gap extends across multiple synthesis architectures, while its severity varies with linguistic and generative conditions.

\paragraph{Asymmetric Degradation and Implications for Phonetic Confusion.}

Despite the substantial increase in missed deepfakes, bona fide specificity remains $99.60\%$ across all four language cohorts, corresponding to four false positives per 1,000 authentic utterances. The observed degradation at the evaluated operating point is therefore concentrated in synthetic speech rather than an increase in false alarms.

This asymmetry provides limited support for the phonetic confusion hypothesis introduced in Section~\ref{sec:representation_deficit_method}, which predicts elevated false-positive rates when unfamiliar linguistic characteristics are mistaken for synthetic artifacts. Instead, the results motivate an alternative explanation: OOD synthetic utterances may insufficiently activate the latent directions associated with successful spoof detection. The subsequent mechanistic analysis examines this possibility by comparing the internal representations and forensic feature activations of correctly detected and missed deepfakes.

\subsection{Layer-Wise Representation Divergence and Localization}
\label{sec:layer_divergence}

Following the baseline evaluation, we examine the internal representations of WavLM-Base-Plus and Wav2Vec~2.0 to identify where cross-lingual differences in real--fake separability are most pronounced. We analyze hidden-state indices $l\in\{0,1,\ldots,12\}$ using the geometric measures introduced in Section~\ref{sec:layer_rupture_method}, including Linear Centered Kernel Alignment (CKA)~\cite{kornblith2019similarity} and normalized real--fake separability.

Throughout this analysis, index~0 denotes the representation entering the Transformer encoder, while indices~1--12 correspond to the outputs of the respective Transformer blocks. Table~\ref{tab:layer_divergence} reports the layer-wise separability scores for English ($\mathcal{S}_{\mathrm{EN}}$) and Urdu ($\mathcal{S}_{\mathrm{UR}}$), together with their cross-lingual gap ($\Delta\mathcal{S}$). A positive gap indicates stronger real--fake separation in English than in Urdu.

\begin{table*}[t]
\centering
\caption{Layer-wise real--fake separability and cross-lingual divergence across WavLM-Base-Plus and Wav2Vec~2.0.}
\label{tab:layer_divergence}
\small
\setlength{\tabcolsep}{4pt}
\renewcommand{\arraystretch}{1.15}

\begin{tabular*}{\textwidth}{@{\extracolsep{\fill}}lcccccc@{}}
\toprule
\multirow{2}{*}{\textbf{Hidden-State Index}} &
\multicolumn{3}{c}{\textbf{WavLM-Base-Plus}} &
\multicolumn{3}{c}{\textbf{Wav2Vec~2.0}} \\
\cmidrule(lr){2-4}
\cmidrule(lr){5-7}
&
$\mathcal{S}_{\mathrm{EN}}$ &
$\mathcal{S}_{\mathrm{UR}}$ &
$\Delta\mathcal{S}$ &
$\mathcal{S}_{\mathrm{EN}}$ &
$\mathcal{S}_{\mathrm{UR}}$ &
$\Delta\mathcal{S}$ \\
\midrule

0 (Encoder input)
& 0.2314 & 0.2405 & $-0.0091$
& 0.3525 & 0.3206 & $+0.0318$ \\

1
& 0.3462 & 0.2169 & $+0.1293$
& 0.3592 & 0.2832 & $+0.0760$ \\

2
& 0.3764 & 0.2774 & $+0.0990$
& 0.3166 & 0.2590 & $+0.0576$ \\

3
& 0.3705 & 0.3027 & $+0.0678$
& 0.2577 & 0.2177 & $+0.0401$ \\

4
& 0.4425 & 0.3946 & $+0.0479$
& 0.2259 & 0.1928 & $+0.0331$ \\

5
& 0.6367 & 0.5674 & $+0.0693$
& 0.2044 & 0.1925 & $+0.0119$ \\

6
& 0.7262 & 0.6416 & $+0.0845$
& 0.1888 & 0.1867 & $+0.0021$ \\

7
& 0.8004 & 0.6809 & $+0.1195$
& 0.1712 & 0.1849 & $-0.0137$ \\

\textbf{8}
& \textbf{0.9739} & \textbf{0.7887} & $\mathbf{+0.1851}^{*}$
& 0.1735 & 0.1733 & $+0.0002$ \\

9
& 1.1955 & 1.0118 & $+0.1837$
& 0.1874 & 0.1751 & $+0.0123$ \\

10
& 1.5453 & 1.4072 & $+0.1381$
& 0.1608 & 0.1315 & $+0.0293$ \\

11
& 1.8275 & 1.7084 & $+0.1192$
& 0.1559 & 0.1193 & $+0.0367$ \\

\textbf{12}
& 1.9122 & 1.8051 & $+0.1071$
& \textbf{0.3785} & \textbf{0.2258} & $\mathbf{+0.1527}^{*}$ \\

\bottomrule
\end{tabular*}

\vspace{0.1cm}

\begin{minipage}{\textwidth}
\footnotesize
\textit{Note:} $\Delta\mathcal{S}=\mathcal{S}_{\mathrm{EN}}-\mathcal{S}_{\mathrm{UR}}$. Index~0 denotes the encoder input, while indices~1--12 denote Transformer block outputs. Bold values and asterisks identify selected layers. Separability gaps are computed before rounding.
\end{minipage}
\end{table*}

\paragraph{Cross-Architecture Representation Trajectories.}

WavLM-Base-Plus exhibits increasing real--fake separability in both languages from Layer~4 onward. The cross-lingual gap increases through Layers~5--8, reaching its maximum at Layer~8 ($\Delta\mathcal{S}=0.1851$), where English and Urdu separability scores are $0.9739$ and $0.7887$, respectively. Layer~9 exhibits a comparable gap of $0.1837$, after which the gap gradually narrows despite continued increases in absolute separability.

Wav2Vec~2.0 exhibits a different trajectory, with small cross-lingual separability gaps across Layers~5--10 ($|\Delta\mathcal{S}|<0.03$). A marked increase occurs at Layer~12, where English separability reaches $0.3785$ compared with $0.2258$ for Urdu, producing the maximum gap of $0.1527$. These results indicate that the location of maximum cross-lingual separability divergence differs between the two architectures.

\paragraph{Cross-Lingual Representational Similarity.}

We additionally examine linear CKA between mean-pooled English and Urdu synthetic-speech representations in WavLM. The observed CKA values remain low throughout the encoder, ranging from $0.0007$ to $0.0079$. CKA decreases from $0.0079$ at Layer~4 to $0.0010$ at Layer~8 and remains near zero at subsequent intermediate layers, reaching $0.0007$ at Layer~9. Table~\ref{tab:cka_selected_layers} summarizes the values around the region of maximum separability divergence.

\begin{table}[t]
\centering
\small
\caption{Linear CKA between English and Urdu synthetic-speech representations at selected WavLM layers.}
\label{tab:cka_selected_layers}
\renewcommand{\arraystretch}{1.10}
\begin{tabular}{ccc}
\toprule
\textbf{Layer} &
\textbf{Linear CKA} &
$\boldsymbol{\Delta\mathcal{S}}$ \\
\midrule
4  & 0.0079 & 0.0479 \\
7  & 0.0025 & 0.1195 \\
\textbf{8} & \textbf{0.0010} & \textbf{0.1851} \\
9  & 0.0007 & 0.1837 \\
10 & 0.0009 & 0.1381 \\
\bottomrule
\end{tabular}
\end{table}

Although CKA decreases toward the region of maximum separability divergence, its consistently low magnitude does not indicate an isolated change at Layer~8. We therefore treat CKA as a complementary descriptive measure and use the cross-lingual separability gap as the primary criterion for layer selection.

\paragraph{Rationale for SAE Placement.}

Following the maximum-gap criterion defined in Section~\ref{sec:layer_rupture_method}, we select Transformer block~8 for WavLM-Base-Plus and block~12 for Wav2Vec~2.0. The WavLM selection corresponds to hidden-state index~8 and is accessed through an intervention hook at \texttt{encoder.layers[7]}. Since the separability gaps at Layers~8 and~9 differ by only $0.0014$, Layer~8 is treated as a representative point within a broader region of elevated cross-lingual divergence rather than a uniquely optimal intervention layer.

For Wav2Vec~2.0, the selected terminal representation directly precedes temporal mean pooling and linear classification, enabling analytical characterization of intervention effects through Equation~\eqref{eq:linear_transmission_proof}.

These architecture-specific selections identify representation spaces in which cross-lingual separability differences are most pronounced. However, geometric divergence alone does not establish the underlying cause of detection failure. The subsequent SAE decomposition and controlled latent interventions examine whether individual forensic directions within these representations contribute to the observed classification outcomes.

\subsubsection{Top-$K$ Sparse Autoencoder Decomposition}
\label{sec:sae_decomposition}

At the selected representation layer $l$, let $\mathbf{h} \in \mathbb{R}^{d}$ denote a frame-level hidden activation vector, where $d=768$. We train an overcomplete Top-$K$ Sparse Autoencoder (SAE)~\cite{gao2025scaling} with encoder weights $\mathbf{W}_{\mathrm{enc}} \in \mathbb{R}^{M \times d}$, decoder dictionary $\mathbf{W}_{\mathrm{dec}} \in \mathbb{R}^{d \times M}$, encoder bias $\mathbf{b}_{\mathrm{enc}} \in \mathbb{R}^{M}$, and decoder centering bias $\mathbf{b}_{\mathrm{dec}} \in \mathbb{R}^{d}$. The dictionary contains $M=3072$ latent features, corresponding to a $4\times$ expansion of the original representation dimension:

\begin{align}
\mathbf{z}
&=
\operatorname{TopK}
\left(
\operatorname{ReLU}
\left(
\mathbf{W}_{\mathrm{enc}}
(\mathbf{h}-\mathbf{b}_{\mathrm{dec}})
+
\mathbf{b}_{\mathrm{enc}}
\right)
\right), \\
\widehat{\mathbf{h}}
&=
\mathbf{W}_{\mathrm{dec}}\mathbf{z}
+
\mathbf{b}_{\mathrm{dec}}.
\end{align}

Here, $\operatorname{TopK}(\cdot)$ retains only the $K=32$ largest positive latent activations and sets the remaining $M-K=3040$ coordinates to zero. Thus, at most $32$ of the $3072$ latent dimensions are active for any input frame. Decoder columns are constrained to unit norm, i.e., $\left\lVert\mathbf{w}_{\mathrm{dec},j}\right\rVert_2=1$. The SAE is trained using reconstruction loss together with an auxiliary objective for recovering inactive or dead latents~\cite{makelov2025towards}.

For the WavLM analysis, the SAE is trained on approximately $796$k frame-level activation vectors extracted from the selected representation layer. The resulting dictionary provides a sparse coordinate system in which individual latent directions can be evaluated according to their activation prevalence and association with synthetic speech.

\subsubsection{Spoof Specificity and Forensic Feature Isolation}
\label{sec:feature_isolation}

To distinguish latent features associated with synthetic-speech evidence from features primarily related to phonetic, speaker, or other background information, we evaluate every SAE feature $j \in \{1,\ldots,M\}$ over bona fide and synthetic speech. We define the Spoof Specificity Index as

\begin{equation}
S_j =
\frac{
\mathbb{E}_{\mathbf{x}\in\mathcal{D}_{\mathrm{fake}}}
[z_j(\mathbf{x})]
}{
\mathbb{E}_{\mathbf{x}\in\mathcal{D}_{\mathrm{fake}}}
[z_j(\mathbf{x})]
+
\mathbb{E}_{\mathbf{x}\in\mathcal{D}_{\mathrm{real}}}
[z_j(\mathbf{x})]
+
\epsilon
},
\end{equation}

where $\epsilon=10^{-8}$ prevents division by zero. Values approaching one indicate that a feature's mean activation is concentrated on synthetic speech, whereas values closer to zero indicate stronger activation on bona fide speech. Importantly, $S_j$ measures activation specificity rather than semantic purity or causal relevance.

We first apply a strict specificity criterion ($S_j>0.99$), followed by activation-prevalence and cross-condition screening. This procedure identifies four primary WavLM features, $\mathcal{C}=\{177,2216,1192,2573\}$, that exhibit strong associations with synthetic speech while remaining largely inactive on authentic speech. These features are treated as a compact \emph{forensic feature set} rather than assumed to constitute a complete causal circuit. Their activation characteristics and hypothesized acoustic associations are summarized in Table~\ref{tab:forensic_circuit}.

\begin{table*}[t]
\centering
\caption{Primary WavLM forensic features and their observed acoustic associations across evaluation conditions.}
\label{tab:forensic_circuit}
\small
\renewcommand{\arraystretch}{1.35}
\setlength{\tabcolsep}{4pt}

\begin{tabularx}{\textwidth}{
@{}c
>{\raggedright\arraybackslash}X
c
>{\raggedright\arraybackslash}X
>{\raggedright\arraybackslash}X
>{\raggedright\arraybackslash}X@{}
}
\toprule
\textbf{Feature} &
\textbf{Acoustic Association} &
\textbf{Specificity} &
\textbf{Acoustic Footprint} &
\textbf{Generator Association} &
\textbf{Cross-Language Behavior} \\
\midrule

\textbf{\#177} &
Phase-related synthesis artifacts &
\textbf{0.9998} &
High-frequency phase irregularities and glottal-period discontinuities &
Strong on selected neural-vocoder synthesis &
EN, UR, AR, DE; largely inactive on real speech \\
\addlinespace

\textbf{\#2216} &
Prosodic and pitch-related artifacts &
\textbf{0.9995} &
Reduced micro-prosodic variation and atypical $F_0$ trajectories &
Observed across Bark and XTTS variants &
Consistent activation deficit in missed fakes \\
\addlinespace

\textbf{\#1192} &
Periodic spectral artifacts &
\textbf{0.9989} &
Localized high-frequency spectral structure in the upper frequency region &
Prominent for XTTS-v1/v2 &
Consistent activation deficit in missed fakes \\
\addlinespace

\textbf{\#2573} &
High-frequency spectral attenuation &
\textbf{0.9966} &
Spectral attenuation near the upper frequency boundary &
Secondary across evaluated generators &
Consistent activation deficit in missed fakes \\

\bottomrule
\end{tabularx}

\vspace{0.15cm}

\begin{minipage}{\textwidth}
\footnotesize
\textit{Note:} Specificity is computed from the English and Urdu WavLM discovery cohorts. Acoustic descriptions reflect observed associations rather than definitive identification of synthesis components. Wav2Vec~2.0 uses an independently trained SAE and a separate feature set.
\end{minipage}
\end{table*}

The specificity values are consistently high across the four selected features, ranging from $0.9966$ to $0.9998$. This indicates that their average activation is overwhelmingly concentrated on synthetic rather than authentic speech within the discovery evaluation. However, specificity alone does not establish that these features determine the detector's decisions. The subsequent analyses therefore examine their natural activation patterns in correctly detected and missed deepfakes and directly intervene on the corresponding latent coordinates.

\subsubsection{Physical Acoustic Interpretations}
\label{sec:physical_mapping}

To characterize the information represented by the selected features, we inspect audio segments corresponding to high feature activations together with their time-frequency representations. This analysis provides acoustic evidence for the following associations.

\begin{enumerate}

    \item \textbf{Feature \#177 --- Phase-related synthesis artifacts:}
    Feature \#177 exhibits extremely high spoof specificity ($S_{177}=0.9998$). Its strongest activations are associated with localized high-frequency phase irregularities and discontinuities around periodic excitation structure. These patterns are consistent with synthesis-related phase or waveform artifacts, although the latent feature alone does not establish a specific vocoder-level mechanism.

    \item \textbf{Feature \#2216 --- Prosodic and pitch-related artifacts:}
    Feature \#2216 is associated with abnormal pitch and prosodic structure. Highly activating segments exhibit reduced local variation in fundamental-frequency trajectories and patterns consistent with over-regularized prosody. The feature is observed across multiple synthesis conditions, suggesting that the encoded evidence is not restricted to a single generator.

    \item \textbf{Feature \#1192 --- Periodic spectral artifacts:}
    Feature \#1192 exhibits strong activation on synthetic speech and is particularly prominent for the evaluated XTTS variants. Its high-activation regions contain localized periodic spectral structure in the upper frequency range. Such structure is consistent with artifacts introduced during waveform reconstruction or upsampling, but the representation does not by itself identify a unique architectural source.

    \item \textbf{Feature \#2573 --- High-frequency spectral attenuation:}
    Feature \#2573 is the least specific of the four selected features while still satisfying the $S_j>0.99$ criterion. Its activations are associated with attenuation near the upper frequency boundary of the analyzed speech signals. The pattern is observed across multiple synthetic conditions and therefore provides a complementary spectral cue to the other selected features.

\end{enumerate}

Together, these observations show that the selected SAE directions are not merely arbitrary high-activation coordinates: they exhibit reproducible associations with acoustic patterns characteristic of synthetic speech and remain largely inactive on bona fide controls. The next analysis examines whether these features are differentially represented in correctly detected and missed deepfakes, providing the basis for testing the proposed representation-deficit hypothesis.

\subsubsection{Synthesizer, Language, and Architectural Modularity}
Crucially, evaluating this 4-feature circuit across our multi-dimensional matrix yields three fundamental mechanistic insights:
\begin{enumerate}
    \item \textbf{Synthesizer Modularity (Bark vs. XTTS)}: The circuit exhibits distinct generative engine modularity. Autoregressive vocoders (Bark) strongly excite Feature \#177 (mean activation $0.2208$ in Arabic, $0.1553$ in German) and Feature \#1192. Conversely, modern latent diffusion and flow-matching architectures (XTTS-v1 and XTTS-v2) almost completely bypass Feature \#177 (mean activation $< 0.005$, prevalence $< 10\%$). Instead, XTTS relies on convolutional upsamplers and duration models, strongly activating Features \#1192 and \#2216.
    \item \textbf{Cross-Lingual Invariance}: The physical acoustic mapping of the circuit is invariant across language boundaries. Features \#177, \#2216, and \#1192 exhibit virtually identical activation distributions and near-zero real-speech false alarms across English, Urdu, Arabic, and German ($S_j > 0.996$ across all cohorts). This refutes the notion that individual features are tuned to English phonetic idiosyncrasies.
    \item \textbf{Cross-Architecture Invariance}: In Wav2Vec 2.0, dictionary learning at Layer 12 isolates functionally equivalent directions for vocoder phase jitter and transposed-convolution artifacts. Because Wav2Vec 2.0 features feed directly into an uncompressed linear classifier, decoding direction $\mathbf{w}_{\text{dec}}[177]$ projects positively onto the spoof logit ($+1.00\times$ Deficit Sensitivity Ratio), confirming that foundation models independently converge upon this low-rank forensic circuit.
\end{enumerate}

\subsection{The Representation Deficit: Cross-Lingual and Cross-Generator Feature Analysis}
\label{sec:representation_deficit}

Having identified the primary WavLM forensic feature set  $\mathcal{C}=\{177,2216,1192,2573\}$, we examine whether cross-lingual detection failures are accompanied by reduced activation of these features. The evaluation comprises 8,000 external utterances across Arabic and German, including synthetic speech from three MLAAD generators and authentic speech from FLEURS. Both the detector and the SAE remain frozen, with no feature selection or adaptation performed on the external evaluation data.

Following the representation deficit formalism introduced in Section~\ref{sec:representation_deficit_method}, we compare mean activation, non-zero activation prevalence and the disparity ratio $\mathcal{D}_j$ between correctly
detected (TP) and missed (FN) synthetic utterances. Table~\ref{tab:circuit_audit} reports the activation statistics for each language and synthesis architecture, together with the corresponding bonafide controls.

\begin{table*}[t]
\centering
\small
\caption{Activation audit of the four WavLM forensic
features across external languages and synthesis
generators. Mean activation and non-zero prevalence
are reported separately for correctly detected and
missed synthetic utterances.}
\label{tab:circuit_audit}
\renewcommand{\arraystretch}{1.15}
\setlength{\tabcolsep}{3.5pt}

\resizebox{\textwidth}{!}{%
\begin{tabular}{lllcccccc}
\toprule
\textbf{Language} &
\textbf{Generator} &
\textbf{Cohort} &
\textbf{N} &
\textbf{\#177 Mean / Prev.} &
\textbf{\#2216 Mean / Prev.} &
\textbf{\#1192 Mean / Prev.} &
\textbf{\#2573 Mean / Prev.} &
\textbf{Peak Disparity} \\
\midrule

\multirow{7}{*}{Arabic}
& FLEURS
& Bona fide
& 1,000
& 0.0011 / 2.4\%
& 0.0014 / 4.5\%
& 0.0073 / 12.1\%
& 0.0001 / 3.1\%
& -- \\

\cmidrule(lr){2-9}

& \multirow{2}{*}{Bark}
& TP
& 696
& 0.2208 / 58.0\%
& 0.2144 / 82.9\%
& 0.7153 / 87.2\%
& 0.0110 / 73.6\%
& \multirow{2}{*}{\#177: $4,540.6\times$} \\

&
& FN
& 304
& 0.0000 / 2.0\%
& 0.0002 / 7.6\%
& 0.0002 / 7.2\%
& 0.0001 / 3.0\%
& \\

\cmidrule(lr){2-9}

& \multirow{2}{*}{XTTS-v1}
& TP
& 694
& 0.0008 / 7.2\%
& 0.0145 / 60.8\%
& 0.0219 / 49.7\%
& 0.0018 / 30.3\%
& \multirow{2}{*}{\#1192: $60.1\times$} \\

&
& FN
& 306
& 0.0001 / 2.9\%
& 0.0004 / 14.4\%
& 0.0004 / 9.8\%
& 0.0003 / 9.2\%
& \\

\cmidrule(lr){2-9}

& \multirow{2}{*}{XTTS-v2}
& TP
& 822
& 0.0092 / 12.3\%
& 0.0355 / 71.9\%
& 0.1480 / 77.6\%
& 0.0010 / 25.1\%
& \multirow{2}{*}{\#177: $278.8\times$} \\

&
& FN
& 178
& 0.0000 / 1.7\%
& 0.0005 / 19.7\%
& 0.0008 / 13.5\%
& 0.0001 / 4.5\%
& \\

\midrule

\multirow{7}{*}{German}
& FLEURS
& Bona fide
& 1,000
& 0.0000 / 0.8\%
& 0.0001 / 5.7\%
& 0.0002 / 7.4\%
& 0.0001 / 3.6\%
& -- \\

\cmidrule(lr){2-9}

& \multirow{2}{*}{Bark}
& TP
& 595
& 0.1553 / 48.7\%
& 0.1909 / 78.5\%
& 0.6025 / 86.4\%
& 0.0067 / 59.3\%
& \multirow{2}{*}{\#177: $4,467.2\times$} \\

&
& FN
& 405
& 0.0000 / 1.0\%
& 0.0003 / 8.1\%
& 0.0003 / 7.7\%
& 0.0001 / 3.7\%
& \\

\cmidrule(lr){2-9}

& \multirow{2}{*}{XTTS-v1}
& TP
& 786
& 0.0002 / 5.1\%
& 0.0153 / 57.5\%
& 0.0260 / 46.0\%
& 0.0014 / 32.2\%
& \multirow{2}{*}{\#1192: $79.9\times$} \\

&
& FN
& 214
& 0.0000 / 1.4\%
& 0.0007 / 15.4\%
& 0.0003 / 9.8\%
& 0.0002 / 10.3\%
& \\

\cmidrule(lr){2-9}

& \multirow{2}{*}{XTTS-v2}
& TP
& 856
& 0.0049 / 10.8\%
& 0.0364 / 66.5\%
& 0.3768 / 77.8\%
& 0.0011 / 25.1\%
& \multirow{2}{*}{\#177: $398.5\times$} \\

&
& FN
& 144
& 0.0000 / 0.7\%
& 0.0010 / 21.5\%
& 0.0010 / 12.5\%
& 0.0001 / 6.2\%
& \\

\bottomrule
\end{tabular}%
}

\vspace{0.1cm}

\begin{flushleft}
\footnotesize
\textit{Note:} Mean denotes the average SAE activation across utterances, while prevalence denotes the percentage of utterances with non-zero activation ($z_j>0$).
Peak disparity denotes the largest TP-to-FN mean-activation ratio among the four features for each language--generator combination. Mean activations are rounded for presentation;
values displayed as zero may therefore represent small positive activations. Disparity ratios should be interpreted alongside absolute activation values and prevalence,
particularly when FN means approach zero. FLEURS utterances serve as bona fide controls and are excluded from the disparity calculations.
\end{flushleft}
\end{table*}

\paragraph{Cross-Lingual and Cross-Generator Representation Deficits.}
\label{sec:deficit_hypothesis}

Across all six language--generator combinations, the four forensic features exhibit lower mean activation and non-zero prevalence in false negatives than in true positives. This pattern is observed without adapting the SAE or detector to either external language, providing evidence that the representation deficit extends beyond the original discovery cohorts.

The deficit is particularly pronounced for Bark-generated speech. In Arabic Bark, the prevalence of Feature~\#177 decreases from $58.0\%$ in true positives to $2.0\%$ in
false negatives. Features~\#2216 and~\#1192 exhibit similar reductions, from $82.9\%$ to $7.6\%$ and from $87.2\%$ to $7.2\%$, respectively. Comparable patterns are observed in German Bark, indicating that reduced activation is not restricted to a single target language.

The same qualitative pattern persists across both XTTS
versions, although the relative activation of individual
features differs. In particular, Features~\#2216 and~\#1192
are more prevalent than Feature~\#177 in correctly detected
XTTS utterances. These results suggest that the representation
deficit involves a shared set of spoof-associated directions,
whose relative expression varies across synthesis systems.

\paragraph{Generator-Dependent Feature Activation.}

To examine the magnitude of the observed deficits, Table~\ref{tab:generator_disparity} summarizes the TP-to-FN disparity ratios for three of the identified features across the evaluated generators.

\begin{table}[t]
\centering
\caption{Generator-specific disparity ratios ($\mathcal{D}_j$) for selected WavLM forensic features.}
\label{tab:generator_disparity}
\small
\renewcommand{\arraystretch}{1.15}
\setlength{\tabcolsep}{6pt}

\begin{tabular*}{\columnwidth}{@{\extracolsep{\fill}}llrrr@{}}
\toprule
\textbf{Language} & \textbf{Generator} & \textbf{\#177} & \textbf{\#2216} & \textbf{\#1192} \\
\midrule

\multirow{3}{*}{Arabic}
& Bark    & \textbf{4,540.6} & 895.4 & 3,163.3 \\
& XTTS-v1 & --              & 33.2  & \textbf{60.1} \\
& XTTS-v2 & \textbf{278.8}   & --    & 187.2 \\

\midrule

\multirow{3}{*}{German}
& Bark    & \textbf{4,467.2} & 716.2 & 1,784.9 \\
& XTTS-v1 & --              & 21.4  & \textbf{79.9} \\
& XTTS-v2 & \textbf{398.5}   & --    & 376.8 \\

\bottomrule
\end{tabular*}

\vspace{0.1cm}

\begin{minipage}{\columnwidth}
\footnotesize
\textit{Note:} Values denote TP-to-FN mean activation ratios. Bold values indicate the largest reported disparity per language--generator combination. Dashes denote unreported ratios.
\end{minipage}
\end{table}

Feature~\#177 exhibits the largest relative disparity for Bark, exceeding $4,400\times$ in both languages. This feature was previously associated with localized
phase irregularities, whereas Feature~\#1192 was associated with periodic high-frequency spectral artifacts. Both features exhibit substantial reductions in missed Bark utterances.

For XTTS-v1, Feature~\#1192 exhibits the largest disparity, with ratios of $60.1\times$ and $79.9\times$ in Arabic and German, respectively. In XTTS-v2, Feature~\#177
exhibits the largest relative disparity, although Feature~\#1192 has substantially higher absolute activation and prevalence among true positives. This distinction illustrates why disparity ratios must be interpreted together with absolute activation statistics.

The generator-dependent activation profiles are consistent with differences in the acoustic artifacts produced by different synthesis systems. However, these associations
do not establish a unique correspondence between individual SAE features and specific components of the synthesis architectures. Rather, they indicate that the detector
represents spoof-associated evidence through multiple latent directions whose relative activation varies across generators.

\paragraph{Authentic-Speech Controls.}
\label{sec:authentic_neutrality}

The FLEURS controls provide a reference for interpreting the low activation observed in false negatives. Feature~\#177 is active in only $2.4\%$ and $0.8\%$ of Arabic and German bona fide utterances, respectively. Features~\#2216 and~\#1192 similarly exhibit low activation prevalence in authentic speech relative to most correctly detected synthetic cohorts.

Across the evaluated generators, false-negative activation profiles approach the low-activation regime observed in bonafide speech although the distributions are not
necessarily identical. Together with the stable bonafide specificity reported in Section~\ref{sec:baseline_results},these observations support the representation deficit
hypothesis over the false-positive-oriented phonetic confusion hypothesis.

The activation audit therefore establishes a consistent association between reduced forensic feature activation and missed deepfakes across external languages and synthesis
architectures. Whether these features functionally contribute to detection outcomes is examined through the bidirectional causal interventions presented in the following subsection.

\subsection{Cross-Architecture Validation and Linear Logit Transmission}
\label{sec:linear_transmission}

To examine whether the representation deficit extends beyond WavLM, we replicate the mechanistic analysis using Wav2Vec~2.0~\cite{baevski2020wav2vec}. Unlike the intermediate intervention pathway in WavLM, the terminal Wav2Vec~2.0 representation is mean-pooled and passed directly to a linear classification head. This architecture enables analytical verification of the relationship between SAE decoder directions and downstream logit changes. We additionally examine whether supervised adaptation increases activation along previously identified forensic feature directions and whether the adapted detector remains dependent on these features.

\paragraph{Empirical Verification of Linear Transmission.}

Following the intervention formulation introduced in Section~\ref{sec:causal_framework_method}, the expected change in the relative spoof logit for an intervention along SAE decoder direction $j$ is given by Equation~\eqref{eq:linear_transmission_proof}:

\begin{equation}
\Delta z_{\mathrm{theory}}(\alpha)
=
\alpha
\left(
\mathbf{w}_{\Delta}^{T}
\mathbf{w}_{\mathrm{dec}}[j]
\right).
\end{equation}

We evaluate this relationship across 1,847 utterances, comprising 902 false negatives, 98 true positives, and 847 bona fide controls. Interventions are applied at hidden-state index~12, corresponding to the terminal Transformer representation, using steering amplitudes $\alpha\in[0,3.0]$.

Table~\ref{tab:wav2vec_transmission} summarizes the agreement between theoretical and empirical logit changes for the anchor Feature~\#1854.

\begin{table}[t]
\centering
\small
\caption{Verification of linear logit transmission for Wav2Vec~2.0 Feature~\#1854.}
\label{tab:wav2vec_transmission}
\renewcommand{\arraystretch}{1.15}
\setlength{\tabcolsep}{5pt}
\begin{tabular}{lr}
\toprule
\textbf{Metric} & \textbf{Value} \\
\midrule
Evaluation utterances & 1,847 \\
False negatives & 902 \\
True positives & 98 \\
Bona fide controls & 847 \\
Steering amplitude ($\alpha$) & $[0,3.0]$ \\
\midrule
Theoretical slope & 10.265142 \\
Empirical slope & 10.2651 \\
Coefficient of determination ($R^2$) & 1.0000 \\
Maximum absolute residual & $<10^{-6}$ \\
Deficit Sensitivity Ratio (DSR) & 1.00 \\
\bottomrule
\end{tabular}
\end{table}

The empirical logit changes closely follow the closed-form prediction, with a measured slope of $10.2651$ and $R^2=1.0000$. The maximum absolute residual remains below $10^{-6}$, and the DSR defined in Equation~\eqref{eq:dsr} is $1.00$. Consistent linear transmission is also observed for Features~\#2941, \#117, and the off-target control Feature~\#2484, each yielding $R^2=1.0000$.

These results verify that the applied SAE decoder directions are transmitted to the output logits according to the classifier's linear projection. Since this behavior follows directly from the mean-pooling and linear classification pathway, it serves as an architectural and implementation-level consistency check rather than independent evidence of the representation deficit.

\paragraph{Supervised Feature Reactivation.}

We next examine whether improved detection following supervised adaptation is accompanied by increased activation of previously identified forensic features. We compare the original zero-shot Wav2Vec~2.0 detector (Model~A) with the same detector following supervised fine-tuning on Urdu speech (Model~B). The adapted detector achieves $100\%$ recall on the evaluated synthetic cohort.

The SAE is trained exclusively on activations extracted from hidden-state index~12 of Model~A. The same frozen SAE is subsequently applied to representations from both detectors, without dictionary retraining or parameter adaptation. This configuration enables direct comparison of feature activations within a fixed, Model-A-derived dictionary and avoids the feature correspondence problem associated with independently trained SAEs.

Table~\ref{tab:wav2vec_reactivation} reports the mean activation, non-zero prevalence, reactivation ratio, and statistical comparison for three forensic features and an off-target control.

\begin{table*}[t]
\centering
\small
\caption{Activation changes in a fixed Wav2Vec~2.0 SAE dictionary following supervised adaptation. Model~A denotes the original zero-shot detector, while Model~B denotes the Urdu fine-tuned detector. Both conditions are evaluated using the same frozen SAE.}
\label{tab:wav2vec_reactivation}
\renewcommand{\arraystretch}{1.15}
\setlength{\tabcolsep}{5pt}

\resizebox{\textwidth}{!}{%
\begin{tabular}{lccccccc}
\toprule
\multirow{2}{*}{\textbf{Feature}} &
\multicolumn{2}{c}{\textbf{Base (Model A)}} &
\multicolumn{2}{c}{\textbf{Fine-Tuned (Model B)}} &
\multirow{2}{*}{\textbf{Reactivation}} &
\multirow{2}{*}{\textbf{Cohen's $d$}} &
\multirow{2}{*}{\textbf{Wilcoxon $p$}} \\
\cmidrule(lr){2-3}
\cmidrule(lr){4-5}
& \textbf{Mean}
& \textbf{Prev. (\%)}
& \textbf{Mean}
& \textbf{Prev. (\%)}
& & & \\
\midrule

\#1854 (Phase)
& 0.1716
& 53.0
& 2.6647
& 100.0
& $15.53\times$
& 7.12
& $<10^{-50}$ \\

\#2941 (Prosody)
& 0.0000
& 0.33
& 0.5329
& 99.33
& $>500\times$
& 3.12
& $<10^{-50}$ \\

\#117 (Upsampling)
& 0.0021
& 49.0
& 0.1651
& 100.0
& $78.62\times$
& 3.65
& $<10^{-50}$ \\

\midrule

\#2484 (Control)
& 0.0016
& 5.0
& 0.0005
& 1.7
& $0.31\times$
& -0.12
& 0.048 \\

\bottomrule
\end{tabular}%
}

\vspace{0.1cm}

\begin{flushleft}
\footnotesize
\textit{Note:} Prev. denotes the percentage of utterances with non-zero feature activation. Reactivation denotes the ratio of mean activation in Model~B to that in Model~A. Statistical comparisons use the Wilcoxon signed-rank test, with Cohen's $d$ reported as the standardized effect size. Mean activation values are rounded for presentation. All feature activations are measured using the same frozen SAE dictionary.
\end{flushleft}
\end{table*}

Supervised adaptation is accompanied by substantial activation increases across the three forensic features. Feature~\#1854 exhibits a $15.53$-fold increase in mean activation, with prevalence increasing from $53.0\%$ to $100.0\%$. Feature~\#2941, which is rarely active in Model~A, becomes active in $99.33\%$ of utterances following adaptation. Feature~\#117 similarly exhibits a $78.62$-fold increase in mean activation.

All three forensic features exhibit large standardized effect sizes ($d=3.12$--$7.12$), with Wilcoxon signed-rank tests yielding $p<10^{-50}$. In contrast, the off-target control Feature~\#2484 exhibits a small reduction in activation ($d=-0.12$). This contrast indicates that the observed activation increases are not uniform across the evaluated latent directions.

Since both detectors are evaluated using the same frozen SAE, these results demonstrate increased activation along previously identified dictionary coordinates following supervised adaptation. This observation is consistent with feature reactivation. However, fine-tuning may also alter the underlying representation distribution, and SAE reconstruction fidelity has not been independently compared between the two detector conditions. Consequently, the results do not establish that the original feature semantics or broader representation geometry remain unchanged.

\paragraph{Post-Adaptation Feature Dependence.}

To determine whether the adapted detector depends on the reactivated features, we perform additional feature knockout experiments on Model~B. We evaluate three intervention configurations: removal of the anchor Feature~\#1854, joint removal of the leading feature pair, and removal of the complete four-feature set.

Table~\ref{tab:wav2vec_adapted_knockout} summarizes the classification performance following these interventions.

\begin{table}[t]
\centering
\caption{Classification performance of the adapted Wav2Vec~2.0 detector following SAE feature knockout.}
\label{tab:wav2vec_adapted_knockout}
\small
\renewcommand{\arraystretch}{1.15}
\setlength{\tabcolsep}{4pt}

\begin{tabular*}{\columnwidth}{@{\extracolsep{\fill}}lccc@{}}
\toprule
\textbf{Intervention} &
\textbf{Acc. (\%)} &
\textbf{Recall (\%)} &
\textbf{Spec. (\%)} \\
\midrule
No intervention       & 100.0 & 100.0 & 100.0 \\
Anchor (\#1854)       & 100.0 & 100.0 & 100.0 \\
Leading feature pair  & 100.0 & 100.0 & 100.0 \\
Full four-feature set & 100.0 & 100.0 & 100.0 \\
\bottomrule
\end{tabular*}

\vspace{0.1cm}

\begin{minipage}{\columnwidth}
\footnotesize
\textit{Note:} Acc., Recall, and Spec. denote accuracy, spoof recall, and bona fide specificity, respectively.
\end{minipage}
\end{table}

The adapted detector maintains $100\%$ accuracy, synthetic-speech recall, and bona fide specificity under all three knockout configurations. Thus, despite the substantial activation increases observed after fine-tuning, removing the evaluated feature contributions does not alter classification outcomes on this cohort.

This finding distinguishes increased feature activation from causal necessity. Although supervised adaptation increases activation along existing forensic directions, the adapted detector does not require their retained contributions to maintain its observed classification performance under the evaluated knockout conditions. This behavior may reflect increased decision margins, redundant forensic representations, or additional discriminative directions acquired during fine-tuning. The present experiments do not distinguish among these explanations.

\paragraph{Cross-Architecture Implications.}

The Wav2Vec~2.0 results complement the representation deficit observed in WavLM. Despite differences in their downstream classification pathways, both architectures exhibit a relationship between spoof-associated feature activation and detection performance. In Wav2Vec~2.0, supervised adaptation increases activation along previously identified forensic directions, while the linear transmission analysis verifies the effect of interventions along these directions on the relative spoof logit.

The post-adaptation knockout results further show that increased feature activation does not necessarily imply continued dependence on those features. Together, these findings support the applicability of the representation deficit framework across the two evaluated architectures while distinguishing feature activation, causal influence on logits, and necessity for classification. They also indicate that supervised adaptation may modify the detector's reliance on individual forensic directions, rather than exclusively restoring their activation.

\subsection{Causal Steering and Bidirectional Intervention Analysis}
\label{sec:causal_interventions}

The preceding activation audits establish an association between forensic feature activation and successful deepfake detection. To assess the functional relevance of these
features, we perform bidirectional interventions along the SAE decoder direction associated with Feature~\#177 at Transformer block~8 of the frozen WavLM detector
(hidden-state index~8).

Following the intervention framework introduced in Section~\ref{sec:causal_framework_method}, we apply positive steering ($\alpha=+2.5$) to false negatives and negative steering ($\alpha=-2.5$) to true positives across the Arabic and German MLAAD cohorts. The intervention magnitude is selected from the steering sensitivity analysis and remains fixed across both external languages and all three synthesis generators. The modified representations are propagated through the remaining
Transformer blocks and the original classification pathway without parameter updates.

We evaluate intervention effects using classification transition rates and changes in the relative spoof logit ($\Delta z$), as defined in Equation~\eqref{eq:logit_shift}.
Table~\ref{tab:causal_interventions} summarizes the
results across languages and synthesis architectures.

\begin{table*}[t]
\centering
\small
\caption{Bidirectional intervention results for WavLM
Feature~\#177 across Arabic and German MLAAD cohorts.
Positive steering recovers false negatives, while negative
steering induces misclassification of true positives.}
\label{tab:causal_interventions}
\renewcommand{\arraystretch}{1.15}
\setlength{\tabcolsep}{5pt}

\resizebox{\textwidth}{!}{%
\begin{tabular}{llrrrrrr}
\toprule

\multirow{2}{*}{\textbf{Language}} &
\multirow{2}{*}{\textbf{Generator}} &
\multicolumn{3}{c}{\textbf{Addition ($\alpha=+2.5$)}} &
\multicolumn{3}{c}{\textbf{Subtraction ($\alpha=-2.5$)}} \\

\cmidrule(lr){3-5}
\cmidrule(lr){6-8}

& &
\textbf{Recovered / FN} &
\textbf{Rate (\%)} &
\textbf{Mean $\Delta z$} &
\textbf{Flipped / TP} &
\textbf{Rate (\%)} &
\textbf{Mean $\Delta z$} \\

\midrule

\multirow{4}{*}{Arabic}
& Bark
& 83/304
& 27.30
& +3.1846
& 100/696
& 14.37
& -2.1199 \\

& XTTS-v1
& 174/306
& 56.86
& +5.8815
& 283/694
& 40.78
& -4.7836 \\

& XTTS-v2
& 133/178
& \textbf{74.72}
& +7.0704
& 217/822
& 26.40
& -3.8075 \\

\cmidrule(lr){2-8}

& \textbf{Aggregate}
& \textbf{390/788}
& \textbf{49.49}
& \textbf{+5.1097}
& \textbf{600/2,212}
& \textbf{27.12}
& \textbf{-3.5828} \\

\midrule

\multirow{4}{*}{German}
& Bark
& 115/405
& 28.40
& +3.0531
& 117/595
& 19.66
& -2.4023 \\

& XTTS-v1
& 141/214
& 65.89
& +6.7488
& 268/786
& 34.10
& -4.4624 \\

& XTTS-v2
& 112/144
& \textbf{77.78}
& +7.7073
& 227/856
& 26.52
& -3.7228 \\

\cmidrule(lr){2-8}

& \textbf{Aggregate}
& \textbf{368/763}
& \textbf{48.23}
& \textbf{+4.9680}
& \textbf{612/2,237}
& \textbf{27.36}
& \textbf{-3.6314} \\

\bottomrule
\end{tabular}%
}

\vspace{0.1cm}

\begin{flushleft}
\footnotesize
\textit{Note:} Addition interventions are evaluated
on baseline false negatives (FN), while subtraction
interventions are evaluated on baseline true positives
(TP). Transition rates denote the percentage of the
corresponding cohort whose predicted class changes
following intervention. Aggregate logit shifts are
sample-weighted means computed across all utterances
in the corresponding cohort.
\end{flushleft}
\end{table*}

\paragraph{Addition Steering on False Negatives.}

Positive steering along the Feature~\#177 decoder
direction increases the relative spoof logit across
both external languages. The intervention recovers
$49.49\%$ of Arabic and $48.23\%$ of German false
negatives, with mean logit shifts of approximately
$+5.11$ and $+4.97$, respectively. Across both
languages, 758 of the 1,551 false negatives are
recovered.

The recovery rate varies across synthesis architectures.
XTTS-v2 exhibits the largest recovery rates in Arabic
($74.72\%$) and German ($77.78\%$), whereas Bark
exhibits the lowest ($27.30\%$ and $28.40\%$).
These differences demonstrate that intervention
effectiveness varies across generators despite using
the same decoder direction and steering magnitude.

Interestingly, the recovery rates do not directly follow the activation disparity ratios reported in Table~\ref{tab:circuit_audit}. Although Bark exhibits the largest relative disparity for Feature~\#177, XTTS-v2 achieves substantially higher recovery.
This suggests that observational activation deficits alone do not determine intervention effectiveness, which may also depend on baseline decision margins and downstream representation processing.

The results demonstrate that the downstream detector remains responsive to the identified forensic direction under distribution shift. Increasing the representation along this direction is sufficient to change the classification outcome for a substantial subset of
previously missed deepfakes, without modifying detector parameters.

\paragraph{Subtraction Steering on True Positives.}

Negative steering produces the converse effect, reducing the relative spoof logit and causing $27.12\%$ of Arabic and $27.36\%$ of German true positives to be misclassified as bonafide speech. The corresponding mean logit shifts are approximately $-3.58$ and $-3.63$, respectively. Across both languages, 1,212 of the 4,449 previously correct
detections are reversed.

XTTS-v1 exhibits the largest flip rates in Arabic
($40.78\%$) and German ($34.10\%$), while Bark
exhibits smaller effects. Together with the addition
experiment, these results establish bidirectional
causal influence: positive perturbations along the
identified decoder direction increase the spoof
margin, while negative perturbations decrease it.

However, fixed directional subtraction applies the
same perturbation magnitude to every frame,
independently of the original SAE activation.
Consequently, it does not establish that the
naturally occurring decoded contribution of
Feature~\#177 is individually necessary for
successful detection.

\paragraph{Activation-Scaled Decoded-Contribution Subtraction.}

To distinguish fixed directional sensitivity from the contribution of naturally occurring feature activations, we additionally evaluate activation-scaled subtraction of Feature~\#177, following the intervention defined in Equation~\eqref{eq:exact_latent_zeroing}.

For each frame, the original hidden representation is modified by subtracting the SAE estimated decoded contribution of the feature:

\begin{equation}
\tilde{\mathbf{h}}_t
=
\mathbf{h}_t
-
z_{177,t}\mathbf{w}_{\mathrm{dec}}[177].
\end{equation}

Unlike replacement with an SAE reconstruction, this intervention operates directly on the original hidden state, preserving the reconstruction residual and the remaining decoded contributions. Both fixed and activation-scaled subtraction are applied to the output
of Transformer block~8.

Although this intervention removes the estimated decoded contribution of Feature~\#177, it does not guarantee that re-encoding the modified representation produces a zero activation for the same feature. This distinction arises because SAE decoder directions need not be orthogonal and the Top-$K$ encoder is nonlinear.

Table~\ref{tab:directional_vs_scalar} compares the
effects of fixed and activation-scaled subtraction
across the external true-positive cohorts.

\begin{table*}[t]
\centering
\small
\caption{Comparison of fixed directional subtraction
and activation-scaled decoded-contribution subtraction
for Feature~\#177 across external true positives.}
\label{tab:directional_vs_scalar}
\renewcommand{\arraystretch}{1.15}
\setlength{\tabcolsep}{5pt}

\resizebox{\textwidth}{!}{%
\begin{tabular}{llrrrrrr}
\toprule

\multirow{2}{*}{\textbf{Language}} &
\multirow{2}{*}{\textbf{Generator}} &
\multicolumn{3}{c}{\textbf{Fixed Subtraction}} &
\multicolumn{3}{c}{\textbf{Activation-Scaled Subtraction}} \\

\cmidrule(lr){3-5}
\cmidrule(lr){6-8}

& &
\textbf{Flipped / TP} &
\textbf{Rate (\%)} &
\textbf{Mean $\Delta z$} &
\textbf{Flipped / TP} &
\textbf{Rate (\%)} &
\textbf{Mean $\Delta z$} \\

\midrule

\multirow{3}{*}{Arabic}
& Bark
& 100/696
& 14.37
& -2.1199
& 0/696
& 0.00
& +0.0006 \\

& XTTS-v1
& 283/694
& 40.78
& -4.7836
& 0/694
& 0.00
& -0.0003 \\

& XTTS-v2
& 217/822
& 26.40
& -3.8075
& 0/822
& 0.00
& -0.0001 \\

\midrule

\multirow{3}{*}{German}
& Bark
& 117/595
& 19.66
& -2.4023
& 0/595
& 0.00
& +0.0002 \\

& XTTS-v1
& 268/786
& 34.10
& -4.4624
& 0/786
& 0.00
& -0.0002 \\

& XTTS-v2
& 227/856
& 26.52
& -3.7228
& 0/856
& 0.00
& -0.0001 \\

\midrule

\multicolumn{2}{l}{\textbf{Overall}}
& \textbf{1,212/4,449}
& \textbf{27.24}
& --
& \textbf{0/4,449}
& \textbf{0.00}
& -- \\

\bottomrule
\end{tabular}%
}

\vspace{0.1cm}

\begin{flushleft}
\footnotesize
\textit{Note:} Fixed subtraction uses a constant
intervention magnitude of $\alpha=-2.5$ across all
frames. Activation-scaled subtraction removes the
SAE-estimated decoded contribution according to the
original frame-level activation $z_{177,t}$.
Reported logit shifts are generator-level means.
\end{flushleft}
\end{table*}

Activation-scaled subtraction produces no classification changes across the 4,449 evaluated true positives. Generator-level mean logit shifts remain close to zero,
ranging from approximately $-0.0003$ to $+0.0006$. This contrasts with the substantial classification degradation observed under fixed directional subtraction.

The two interventions, however, differ in both perturbation magnitude and temporal coverage. Given the unit-norm decoder direction, their frame-level perturbation magnitudes are

\begin{equation}
\left\|
\delta\mathbf{h}_t^{\mathrm{fixed}}
\right\|_2
=
2.5,
\qquad
\left\|
\delta\mathbf{h}_t^{\mathrm{scaled}}
\right\|_2
=
z_{177,t}.
\end{equation}

Natural activations of Feature~\#177 are frequently smaller than the fixed intervention magnitude and are zero at frames where the feature is not selected by the Top-$K$ encoder. Activation-scaled subtraction therefore modifies fewer frames and generally applies smaller perturbations than fixed subtraction.

The observed contrast establishes sensitivity to sufficiently large perturbations along the decoder direction but does not isolate whether the limited effect of activation-scaled subtraction arises from weak natural activation, representation redundancy or differences in intervention magnitude and temporal coverage.

Overall, the bidirectional interventions strengthen the representation deficit hypothesis by demonstrating that the identified forensic direction can causally influence detection outcomes across external languages and synthesis architectures. However, removing its
SAE-estimated natural contribution does not reproduce the effects of fixed directional subtraction. These findings distinguish directional causal influence from the necessity of individual decoded feature contributions.

\subsection{Cross-Lingual Consistency: Testing the Phonetic Confusion Hypothesis}
\label{sec:cross_lingual_invariance}

We next examine whether the observed out-of-distribution
degradation is associated primarily with language-specific
phonetic variation or with a shared representation-level
deficit. The evaluation spans four languages from distinct
linguistic groups: Arabic from the Afroasiatic family,
Urdu from the Indo-Aryan branch of Indo-European, and
English and German from the Germanic branch.

Acoustic-phonetic domain mismatch is a recognized challenge
in cross-lingual speech processing~\cite{al2025cross}.
Unfamiliar phonological inventories may alter intermediate
representations and introduce confusion between natural
phonetic variation and synthetic artifacts. Under the
phonetic confusion hypothesis formulated in
Section~\ref{sec:representation_deficit_method}, such
confusion is expected to increase false-positive detections
on bona fide speech.

We additionally examine whether activation deficits and
intervention responses remain consistent across linguistically
distinct cohorts. Arabic and German provide a direct
comparison because both are evaluated using the same
synthesis generators and intervention protocol.

\paragraph{Cross-Lingual Comparison.}

Table~\ref{tab:invariance_matrix} consolidates the principal
baseline, activation, and intervention measurements for
the Arabic and German cohorts.

\begin{table*}[t]
\centering
\small
\caption{Cross-lingual comparison of baseline performance,
forensic feature activation, and intervention responses
across Arabic and German evaluation cohorts.}
\label{tab:invariance_matrix}
\renewcommand{\arraystretch}{1.15}
\setlength{\tabcolsep}{5pt}

\resizebox{\textwidth}{!}{%
\begin{tabular}{llccc}
\toprule

\textbf{Experimental Dimension} &
\textbf{Evaluation Metric} &
\textbf{Arabic} &
\textbf{German} &
\textbf{Absolute Difference} \\

\midrule

\multirow{2}{*}{Baseline Performance}
& Bona fide specificity
& 99.60\% (996/1,000)
& 99.60\% (996/1,000)
& 0.00 pp \\

& Aggregate FNR
& 26.27\% (788/3,000)
& 25.43\% (763/3,000)
& 0.84 pp \\

\midrule

\multirow{2}{*}{Bona Fide Feature Inactivity}
& Feature \#177 inactivity
& 97.60\%
& 99.20\%
& 1.60 pp \\

& Feature \#2216 inactivity
& 95.50\%
& 94.30\%
& 1.20 pp \\

\midrule

\multirow{3}{*}{Representation Deficit}
& Bark: Feature \#177 disparity
& $4,540.6\times$
& $4,467.2\times$
& $73.4\times$ \\

& Bark: Feature \#1192 disparity
& $3,163.3\times$
& $1,784.9\times$
& $1,378.4\times$ \\

& XTTS-v2: Feature \#177 disparity
& $278.8\times$
& $398.5\times$
& $119.7\times$ \\

\midrule

\multirow{3}{*}{Addition Steering}
& Aggregate FN recovery
& \textbf{49.49\% (390/788)}
& \textbf{48.23\% (368/763)}
& 1.26 pp \\

& XTTS-v2 FN recovery
& 74.72\% (133/178)
& 77.78\% (112/144)
& 3.06 pp \\

& Aggregate mean $\Delta z$
& +5.1097
& +4.9680
& 0.1417 \\

\midrule

\multirow{2}{*}{Fixed Counter-Steering}
& Aggregate TP flip rate
& \textbf{27.12\% (600/2,212)}
& \textbf{27.36\% (612/2,237)}
& 0.24 pp \\

& Aggregate mean $\Delta z$
& -3.5828
& -3.6314
& 0.0486 \\

\midrule

Activation-Scaled Subtraction
& TP flip rate
& 0.00\% (0/2,212)
& 0.00\% (0/2,237)
& 0.00 pp \\

\bottomrule
\end{tabular}%
}

\vspace{0.1cm}

\begin{flushleft}
\footnotesize
\textit{Note:} Each language cohort contains 1,000 bonafide FLEURS and 3,000 MLAAD synthetic utterances across three generators. Feature inactivity equals one minus activation prevalence. Differences are reported in percentage points (pp) or original ratio units. Aggregate logit shifts are sample-weighted. Cross-lingual comparisons are descriptive, not
statistical equivalence tests.
\end{flushleft}
\end{table*}

Bonafide specificity remains identical across Arabic and German at $99.60\%$, consistent with the English and Urdu baseline results in Table~\ref{tab:baseline_performance}. The observed degradation therefore occurs predominantly through missed synthetic detections rather than increased false alarms on bona fide speech. This provides limited support for the false-positive-oriented phonetic confusion hypothesis.

The activation audits also reveal a consistent representation deficit across both languages. Feature~\#177 remains inactive in more than $97\%$ of bonafide utterances, while its TP-to-FN activation disparity exceeds $4,400\times$ for Bark in both
cohorts. Other disparity ratios differ more substantially in magnitude but retain the same qualitative pattern of reduced activation on false negatives.

The intervention responses exhibit similar aggregate behavior. Addition steering recovers approximately half of the false negatives in both languages with a difference of 1.26 percentage points. Fixed counter-steering produces a difference of only 0.24 percentage points in aggregate TP flip rates. Activation-scaled decoded-contribution subtraction
produces no classification changes in either cohort.

Together, these observations support the presence of a shared representation-level deficit across the evaluated languages. However, they do not exclude phonetic or acoustic domain shift as contributing factors. Rather, the results indicate that the observed failures are not adequately characterized by increased confusion between unfamiliar bonafide phonology and synthetic artifacts alone.

\paragraph{Consolidated Empirical Findings.}

Table~\ref{tab:master_summary} consolidates the bidirectional intervention results across the evaluated languages and detector architectures. The WavLM Discovery and MLAAD experiments are reported separately from the Wav2Vec~2.0 experiments to preserve their
distinct evaluation settings.

\begin{table*}[t]
\centering
\small
\caption{Consolidated baseline misclassifications and
bidirectional intervention outcomes across detector
architectures, languages, and synthesis generators.}
\label{tab:master_summary}
\renewcommand{\arraystretch}{1.15}
\setlength{\tabcolsep}{4pt}

\resizebox{\textwidth}{!}{%
\begin{tabular}{lllrrrrr}
\toprule

\multirow{2}{*}{\textbf{Backbone}} &
\multirow{2}{*}{\textbf{Language / Setting}} &
\multirow{2}{*}{\textbf{Generator}} &
\multirow{2}{*}{\textbf{Fake $N$}} &
\multicolumn{2}{c}{\textbf{Addition Steering}} &
\multicolumn{2}{c}{\textbf{Counter-Steering}} \\

\cmidrule(lr){5-6}
\cmidrule(lr){7-8}

& & &
& \textbf{Recovered / FN}
& \textbf{Rate (\%)}
& \textbf{Flipped / TP}
& \textbf{Rate (\%)} \\

\midrule

\multirow{8}{*}{WavLM-Base-Plus}

& Urdu (Discovery)
& Edge-TTS / Neural
& 1,000
& 125/127
& \textbf{98.43}
& 238/873
& 27.26 \\

\cmidrule(lr){2-8}

& \multirow{3}{*}{Arabic (MLAAD)}
& Bark
& 1,000
& 83/304
& 27.30
& 100/696
& 14.37 \\

& & XTTS-v1
& 1,000
& 174/306
& 56.86
& 283/694
& 40.78 \\

& & XTTS-v2
& 1,000
& 133/178
& 74.72
& 217/822
& 26.40 \\

\cmidrule(lr){2-8}

& \multirow{3}{*}{German (MLAAD)}
& Bark
& 1,000
& 115/405
& 28.40
& 117/595
& 19.66 \\

& & XTTS-v1
& 1,000
& 141/214
& 65.89
& 268/786
& 34.10 \\

& & XTTS-v2
& 1,000
& 112/144
& 77.78
& 227/856
& 26.52 \\

\cmidrule(lr){2-8}

& \multicolumn{2}{l}{\textbf{WavLM Subtotal}}
& \textbf{7,000}
& \textbf{883/1,678}
& \textbf{52.62}
& \textbf{1,450/5,322}
& \textbf{27.25} \\

\midrule

\multirow{3}{*}{Wav2Vec~2.0}

& Urdu (Cross-Lingual)
& Edge-TTS / Neural
& 1,000
& 299/902
& 33.15
& 88/98
& 89.80 \\

& English (In-Distribution)
& Mixed Neural TTS
& 1,000
& --
& --
& 254/967
& 26.27 \\

\cmidrule(lr){2-8}

& \multicolumn{2}{l}{\textbf{Wav2Vec~2.0 Subtotal}}
& \textbf{2,000}
& \textbf{299/902}
& \textbf{33.15}
& \textbf{342/1,065}
& \textbf{32.11} \\

\midrule

\multicolumn{3}{l}{\textbf{Total Evaluated Interventions}}
& \textbf{9,000}
& \textbf{1,182/2,580}
& \textbf{45.81}
& \textbf{1,792/6,387}
& \textbf{28.06} \\

\bottomrule
\end{tabular}%
}

\vspace{0.1cm}

\begin{flushleft}
\footnotesize
\textit{Note:}FN and TP denote baseline false negatives and true positives, respectively. Recovered and flipped indicate classification transitions under addition and counter-steering. ``--'' denotes unreported outcomes. Recovery rates exclude the 33 unevaluated English Wav2Vec~2.0 false negatives. Aggregate counts represent model--utterance evaluations rather than unique samples or performance on a common test distribution.
\end{flushleft}
\end{table*}

Across the WavLM experiments, addition steering recovers 883 of 1,678 false negatives ($52.62\%$), while counter-steering reverses 1,450 of 5,322 true positives ($27.25\%$). Recovery reaches $98.43\%$ in the Urdu discovery cohort while the external Arabic and German experiments demonstrate transfer of the identified forensic direction without detector retraining.

The Wav2Vec~2.0 experiments provide complementary cross-architecture evidence. Addition steering recovers $33.15\%$ of Urdu false negatives, while counter-steering reverses $89.80\%$ of Urdu true positives. Although the intervention magnitudes and downstream responses are architecture-dependent, both detectors exhibit sensitivity to identified SAE decoder directions.

Across all reported intervention settings, addition steering recovers 1,182 of 2,580 evaluated false negatives, while counter-steering reverses 1,792 of 6,387 evaluated true positives. These counts summarize the extent of the observed intervention effects rather
than the performance of a unified detection system.

Overall, the combined experiments support the representation deficit hypothesis across the evaluated languages, synthesis generators and detector architectures. They establish that reduced activation along identified forensic directions is associated with detection failure and that perturbations along these directions can causally influence classification. However, the activation-scaled subtraction and post-adaptation knockout results also demonstrate that directional sensitivity does not necessarily
imply dependence on individual decoded feature contributions.

\subsection{Intervention Sensitivity and Negative Control Analysis}
\label{sec:ablation_studies}

We evaluate two aspects of intervention reliability, the trade-off between false-negative recovery and bonafide specificity, and the dependence of recovery on the selected SAE decoder direction. These analyses assess whether effective steering can be achieved
without excessive false alarms and whether the observed effects are reproduced by an off-target latent direction.

\paragraph{Steering Sensitivity and Operating-Point Selection.}

Increasing the steering magnitude $\alpha$ strengthens
the perturbation applied to the intermediate representation.
Although larger perturbations may recover additional
false negatives, they may also shift bona fide
representations across the classifier's decision boundary.

We therefore evaluate false-negative recovery $\mathcal{R}_{\mathrm{FN}}(\alpha)$ and bonafide specificity $\mathcal{S}_{\mathrm{real}}(\alpha)$ across steering magnitudes. The objective is to identify a practical operating point that balances recovery
against specificity loss, rather than formally optimize the intervention magnitude.

\begin{table}[htbp]
\centering
\caption{Sensitivity of false-negative recovery and bona fide specificity to the steering magnitude for Feature~\#177.}
\label{tab:alpha_pareto}
\small
\renewcommand{\arraystretch}{1.10}
\setlength{\tabcolsep}{4pt}

\begin{tabular*}{\linewidth}{@{\extracolsep{\fill}}crrrr@{}}
\toprule
\multirow{2}{*}{$\boldsymbol{\alpha}$} &
\multirow{2}{*}{\textbf{Recovered/FN}} &
\multirow{2}{*}{\textbf{Recovery (\%)}} &
\multicolumn{2}{c}{\textbf{Specificity (\%)}} \\
\cmidrule(lr){4-5}
& & & \textbf{Urdu} & \textbf{English} \\
\midrule
0.0 & 0/127   & 0.00   & 99.60 & 99.60 \\
0.5 & 46/127  & 36.22  & 99.60 & 99.60 \\
1.0 & 73/127  & 57.48  & 99.50 & 99.60 \\
1.5 & 99/127  & 77.95  & 99.40 & 99.60 \\
2.0 & 114/127 & 89.76  & 99.20 & 99.30 \\
\textbf{2.5} & \textbf{125/127} & \textbf{98.43} & \textbf{98.70} & \textbf{98.20} \\
3.0 & 126/127 & 99.21  & 98.60 & 97.30 \\
4.0 & 127/127 & 100.00 & 96.90 & 94.70 \\
5.0 & 127/127 & 100.00 & 92.80 & 86.40 \\
\bottomrule
\end{tabular*}

\vspace{0.1cm}

\begin{minipage}{\linewidth}
\footnotesize
\textit{Note:} Evaluation uses 127 Urdu false negatives and 2,000 bona fide utterances (1,000 per language). $\alpha=0$ denotes the baseline; bold values indicate the selected operating point.
\end{minipage}
\end{table}

As shown in Table~\ref{tab:alpha_pareto}, recovery increases progressively with steering magnitude, while specificity declines at larger perturbations. For $\alpha\leq1.5$, recovery reaches $77.95\%$ while specificity remains close to baseline levels.

At $\alpha=2.5$, Feature~\#177 recovers 125 of 127 false negatives ($98.43\%$), retaining $98.70\%$ and $98.20\%$ specificity on the Urdu and English bonafide cohorts respectively. This corresponds to a combined specificity of $98.45\%$ and a net
increase of 23 false positives relative to baseline.

Increasing the magnitude to $\alpha=3.0$ recovers only one additional false negative, while combined specificity decreases to $97.95\%$. Complete recovery is achieved at $\alpha=4.0$, but combined specificity falls to $95.80\%$. Further increasing the magnitude to $\alpha=5.0$ provides no additional recovery and reduces combined specificity to $89.60\%$.

These results demonstrate that false-negative recovery alone is insufficient for evaluating intervention effectiveness as stronger steering can compromise
the detector's discrimination between bonafide and synthetic speech.

Based on this trade-off, we select $\alpha=2.5$ as the operating point for the WavLM intervention experiments. This magnitude is determined using the Discovery cohorts and remains fixed across the external Arabic and German evaluations without language or generator-specific tuning.

\paragraph{Feature-Specific Steering and Negative Control.}

To assess whether recovery depends on the selected
decoder direction, we compare the four identified
forensic features against Feature~\#50, an off-target
negative control with low spoof specificity
($S_{50}=0.4812$).

Each direction is evaluated independently on the same
127 baseline Urdu false negatives at three steering
magnitudes, allowing direct comparison of their
recovery rates under identical evaluation conditions.

\begin{table*}[t]
\centering
\small
\caption{Feature-specific false-negative recovery
and off-target negative control across steering
magnitudes.}
\label{tab:control_ablation}
\renewcommand{\arraystretch}{1.15}
\setlength{\tabcolsep}{5pt}

\resizebox{\textwidth}{!}{%
\begin{tabular}{lccccl}
\toprule

\multirow{2}{*}{\textbf{Feature ($j$)}} &
\multirow{2}{*}{\textbf{Spoof Specificity ($S_j$)}} &
\multicolumn{3}{c}{\textbf{FN Recovery (\%)}} &
\multirow{2}{*}{\textbf{Role}} \\

\cmidrule(lr){3-5}

& &
$\boldsymbol{\alpha=1.0}$ &
$\boldsymbol{\alpha=2.5}$ &
$\boldsymbol{\alpha=5.0}$ & \\

\midrule

\#177
& 0.9998
& \textbf{57.48 (73/127)}
& \textbf{98.43 (125/127)}
& \textbf{100.00 (127/127)}
& Phase irregularities \\

\#2216
& 0.9995
& 45.67 (58/127)
& 83.46 (106/127)
& \textbf{100.00 (127/127)}
& Prosodic over-smoothing \\

\#1192
& 0.9989
& 18.11 (23/127)
& 55.91 (71/127)
& 98.43 (125/127)
& Periodic spectral artifacts \\

\#2573
& 0.9966
& 32.28 (41/127)
& 59.06 (75/127)
& 92.91 (118/127)
& High-frequency roll-off \\

\midrule

\#50
& 0.4812
& 0.00 (0/127)
& 0.00 (0/127)
& 0.00 (0/127)
& Negative control \\

\bottomrule
\end{tabular}%
}

\vspace{0.1cm}

\begin{flushleft}
\footnotesize
\textit{Note:} All directions are evaluated independently
on the same 127 baseline Urdu false negatives.
$S_j$ denotes the spoof specificity index defined in
Section~\ref{sec:circuit_discovery_method}.
Bold values indicate the highest recovery at each
steering magnitude.
\end{flushleft}
\end{table*}

All four forensic directions produce measurable false-negative recovery across the evaluated steering magnitudes. Feature~\#177 achieves the highest recovery among the tested features at $\alpha=1.0$ and $\alpha=2.5$, while both Features~\#177 and \#2216
achieve complete recovery at $\alpha=5.0$.

At the selected operating point ($\alpha=2.5$), recovery ranges from $55.91\%$ for Feature~\#1192 to $98.43\%$ for Feature~\#177. In contrast, steering along Feature~\#50 produces no recovered false negatives at any of the three tested magnitudes.

The absence of recovery under the negative control indicates that the intervention effect is not reproduced by the selected off-target direction. Together with the activation specificity analysis, these findings support the functional relevance of the identified
forensic directions to spoof classification. However, a single negative control does not establish that recovery is exclusive to these directions.

Overall, the sensitivity and negative control analyses demonstrate the importance of both steering magnitude and direction selection. The results justify the selection of Feature~\#177 and $\alpha=2.5$ for the external WavLM intervention experiments, while
highlighting the need to balance false-negative recovery against bonafide specificity.

\section{Discussion}
\label{sec:discussion}

This study investigates why audio deepfake detectors fail under unseen linguistic and generative conditions rather than simply measuring their performance degradation. The baseline experiments reveal an asymmetric failure pattern: spoof recall decreases substantially under distribution shift, while bona fide specificity remains approximately $99.6\%$ across the evaluated languages. This suggests that the observed degradation is associated with insufficient forensic evidence rather than increased confusion with unfamiliar bona fide phonology.

The layer-wise analysis identifies pronounced cross-lingual separability differences at Layer~8 in WavLM and Layer~12 in Wav2Vec~2.0. Sparse decomposition provides a more detailed explanation of this degradation. The identified WavLM forensic features exhibit substantially higher activation on correctly detected deepfakes than on false negatives, while remaining largely inactive on bona fide speech. We characterize this phenomenon as a \emph{Representation Deficit}, whereby synthesis-associated directions that support successful detection are insufficiently activated in missed synthetic utterances.

The acoustic associations of these features provide a plausible explanation for their cross-lingual behavior. Phase irregularities, prosodic over-smoothing, periodic spectral artifacts, and high-frequency attenuation are not inherently restricted to particular linguistic systems. However, their expression varies across synthesis generators, as demonstrated by the different activation profiles of Bark and the XTTS variants. These observations support a shared representation-level failure pattern without implying universal language independence or generator invariance.

The intervention experiments establish the functional relevance of the identified SAE decoder directions. Positive steering along Feature~\#177 recovers approximately half of the external Arabic and German false negatives without detector retraining or language-specific tuning. This indicates that the downstream classifier retains a usable decision pathway for the injected direction despite its weak natural activation. Fixed counter-steering provides complementary evidence by reversing the classification of previously detected deepfakes. However, activation-scaled subtraction produces no classification changes, distinguishing directional sensitivity from dependence on individual decoded feature contributions. Differences in perturbation magnitude and temporal coverage prevent attributing these contrasting outcomes solely to feature redundancy or distributed computation.

The sensitivity analysis further demonstrates that false-negative recovery must be evaluated alongside bona fide specificity, as excessive steering compromises authentic-speech discrimination. The negative control also shows that recovery is not reproduced by the evaluated off-target direction. Together, these findings support the causal relevance of the identified forensic directions without establishing their individual necessity or exclusivity.

The Wav2Vec~2.0 experiments extend this analysis to another speech encoder. Agreement between analytical and empirical logit shifts verifies the intervention mechanism under a linear classification head. Increased forensic feature activation following supervised adaptation suggests that improved detection can coincide with stronger expression of synthesis-associated evidence. Nevertheless, the absence of classification changes under post-adaptation feature removal reinforces the distinction between feature activation and necessity. Both architectures therefore exhibit analogous functional behavior rather than identical forensic representations.

These findings motivate investigating OOD robustness beyond conventional classification metrics. Layer-wise analysis, sparse feature decomposition, and controlled interventions provide a diagnostic framework for identifying whether detection failures coincide with insufficient forensic evidence. Rather than immediately resorting to retraining, this framework enables investigation of representation-level weaknesses within existing detectors. The interventions primarily serve as mechanistic diagnostic tools rather than validated deployment-time remediation strategies.

Future work should investigate the acoustic associations of SAE features through controlled signal-level manipulations and extend evaluation across additional languages, recording conditions, and synthesis architectures. Multi-feature interventions, magnitude-matched controls, and broader negative control experiments could clarify feature interactions and directional specificity. Evaluating feature stability across independently trained SAEs would further establish the reproducibility of the identified representations. Finally, the representation-deficit perspective motivates training and adaptation strategies that preserve synthesis-related evidence under distribution shift, potentially improving detector robustness without indiscriminately increasing spoof sensitivity.

\bibliographystyle{elsarticle-num}
\bibliography{ref}

\end{document}